\documentclass[preprint,12pt]{elsarticle}
\usepackage{fullpage} 
\usepackage{amssymb}
\usepackage{amsthm}
\usepackage{amsmath}
\usepackage{bm}
\usepackage{graphicx}
\usepackage{subcaption}
\usepackage{tabularx,caption}
\usepackage{float}
\usepackage{color}
\usepackage{multirow}
\usepackage{booktabs}
\usepackage{diagbox}
\usepackage{algorithm,algpseudocode}

\usepackage{comment}
\usepackage{lineno}
\usepackage{makecell}
\usepackage[hidelinks]{hyperref}
\usepackage[
    authormarkup=none,
    commandnameprefix=ifneeded
]{changes}
\biboptions{sort&compress}
\definechangesauthor[color=blue]{add}
\definechangesauthor[color=red]{del}

\usepackage{placeins}
\journal{XXX}

\begin{document}

\begin{frontmatter}


\title{Learning probability flows from physics for density estimation and generative sampling}

\author[mathhust]{Shuqi Cui}
\author[hust]{Lefeng Xie}
\author[cug]{Xiaoli Chen}
\author[hust]{Fei Fei}
\author[cas]{Tianbai Xiao}
\author[mathhust]{Deng Pan}
\author[mathhust]{Xuhui Meng \fnref{1}}

\address[mathhust]{Institute of Interdisciplinary Research for Mathematics and Applied Science,
School of Mathematics and Statistics, Huazhong University of Science and Technology, Wuhan 430074, China}
\address[hust]{School of Aerospace Engineering, Huazhong University of Science and Technology, 430074 Wuhan, China}
\address[cas]{Center for Interdisciplinary Research in Fluids, Institute of Mechanics, Chinese Academy of Sciences, Beijing 100190, China}
\address[cug]{School of Mathematics and Physics, China University of Geosciences, Wuhan 430074, China}

\fntext[1]{Corresponding author: xuhui\_meng@hust.edu.cn (Xuhui Meng).}

\begin{abstract}
Generative sampling and probability density estimation are fundamental tasks in computational science and engineering. In this work, we develop a unified framework for both tasks in two practically important scenarios: when the target probability density function (PDF) is known up to a normalization constant and when only empirical samples from the target distribution are available. The key idea is to formulate probability transport as an inverse problem governed by the continuity equation, with the score of the target distribution serving as the terminal condition. This formulation eliminates the need to explicitly estimate the normalization constant in the first scenario or reconstruct the target PDF beforehand in the second. Physics-informed neural networks (PINNs) are employed to jointly learn the transport velocity field and the evolving log-density, enabling sample generation through the learned probability flow and direct density evaluation without numerical integration along transport trajectories. Furthermore, the terminal score formulation naturally facilitates amortized sampling and density estimation for parameterized families of distributions without separately learning the parameter-dependent normalization constants. Numerical experiments on Gaussian mixtures and Boltzmann distributions demonstrate the capability of the proposed method to recover multimodal distributions and cross-dimensional dependencies, with improved recovery of low-probability modes compared with the tested normalizing flow models. The applicability of the proposed framework to scientific computing is further demonstrated through nonequilibrium molecular velocity generation and direct moment evaluation for direct simulation Monte Carlo (DSMC) simulations, as well as Bayesian posterior sampling in a high-dimensional latent space. Finally, numerical experiments on a parameterized family of Boltzmann distributions demonstrate the effectiveness of a single pre-trained model for amortized sampling and density estimation without parameter-specific retraining. These results demonstrate the potential of the proposed framework to provide reusable and complementary particle-based and continuous-density representations of complex probability distributions for scientific computing.
\end{abstract}


\end{frontmatter}

\section{Introduction}
\label{sec:introduction}

Sample generation and probability density estimation are fundamental tasks in computational science and engineering. Depending on the available information about the target distribution, two common scenarios arise: (1) the target probability density function (PDF) is known up to a normalization constant, and (2) only a finite number of realizations from the target distribution are available. In both scenarios, we are interested in generating new samples following the target distribution as well as estimating the corresponding normalized PDF. Applications span molecular simulation and statistical physics~\cite{frenkel2023understanding,noe2019boltzmann}, kinetic theory and rarefied gas dynamics~\cite{bird1994molecular,fei2026unified}, Bayesian inference and uncertainty quantification~\cite{gelman2013bayesian,stuart2010inverse}, and modern generative modeling~\cite{kingma2014auto,lipman2023flow,ho2020denoising,song2021scorebased,song2020improved}. For instance, in statistical physics, equilibrium distributions are typically specified through energy functions, while in Bayesian inference, posterior distributions are generally known only up to normalization constants. In many data-driven applications, by contrast, the underlying probability distributions are unknown, and only empirical samples are available.

Beyond sample generation, an explicit representation of the underlying PDF is also of practical importance in many scientific computations. For instance, in particle-based kinetic simulations, such as direct simulation Monte Carlo (DSMC)~\cite{bird1994molecular}, macroscopic quantities are conventionally estimated from finite samples of molecular velocities. The resulting statistical fluctuations can be particularly pronounced when the number of particles is small or when higher-order moments, such as heat flux, are of interest. An explicit approximation of the velocity distribution function provides an alternative means of evaluating these quantities through numerical integration, potentially reducing the statistical fluctuations associated with finite-particle estimators. Meanwhile, samples from the same distribution are still required in particle-based simulations. Furthermore, many scientific applications involve repeated sampling and statistical computations for families of distributions parameterized by physical conditions or observational data. These considerations motivate the development of a unified computational framework that provides both a reusable generative sampler and an explicitly evaluable probability density representation.

Conventional approaches to sampling from unnormalized probability densities include Markov chain Monte Carlo (MCMC) methods~\cite{geyer2011introduction,chib1995understanding,betancourt2017conceptual,neal2011mcmc} and rejection sampling~\cite{gilks1992adaptive}. Despite their theoretical guarantees, MCMC methods may suffer from slow mixing when dealing with multimodal, strongly correlated, or poorly conditioned high-dimensional distributions and often require careful tuning of their transition mechanisms. Rejection sampling and its adaptive variants generate exact samples from the target distribution, but their acceptance rates can deteriorate rapidly with increasing dimensionality when the proposal distribution does not closely match the target. Moreover, these conventional sampling methods do not typically construct a reusable generative mapping or explicitly recover the normalized target PDF. Consequently, statistical quantities of interest are commonly estimated from finite samples and are therefore subject to sampling fluctuations.

Recent advances in deep generative modeling have provided alternative approaches to learning and sampling complex probability distributions. Variational autoencoders~\cite{kingma2014auto,rezende2014stochastic} learn latent representations of empirical data and generate new samples through learned decoders, although direct evaluation of the marginal density is generally intractable. Score-based generative models and diffusion models~\cite{sohl2015deep,ho2020denoising,song2019generative,song2021scorebased} have demonstrated remarkable capabilities in high-dimensional sample generation by learning to reverse a prescribed noising process. More recently, flow matching~\cite{lipman2023flow} and related approaches~\cite{liu2023flow} have been developed to learn time-dependent velocity fields that transport samples from a simple base distribution to a target distribution. However, standard formulations of these generative models primarily rely on samples from the target distribution for training and do not directly exploit the analytical information available in unnormalized target densities. Furthermore, although probability density evaluation is possible through appropriate formulations of these models, it generally requires additional computations, such as numerical integration along probability flow trajectories.

Normalizing flows~\cite{dinh2017density,rezende2015variational,papamakarios2021normalizing}, on the other hand, provide a principled framework for both sample generation and probability density evaluation through the change-of-variables formula. They can also be trained directly from unnormalized target densities, as demonstrated in variational inference and molecular simulations~\cite{rezende2015variational,noe2019boltzmann}. However, conventional discrete normalizing flows require invertible transformations with tractable Jacobian determinants, which can restrict architectural flexibility and pose challenges when constructing expressive models for high-dimensional distributions. Continuous normalizing flows (CNFs)~\cite{chen2018neural,grathwohl2019ffjord} relax these architectural restrictions by parameterizing the transport velocity field using neural networks. Nevertheless, density evaluation typically requires numerical integration of the instantaneous change-of-variables equation, involving repeated evaluations of the divergence of the velocity field. It is therefore desirable to develop a generative framework that accommodates different forms of target distribution information while enabling direct probability density evaluation without imposing explicit invertibility constraints on the neural network architectures.

From a physical perspective, the transformation of a probability distribution through a continuous deterministic flow can be viewed as a transport process governed by the conservation of probability mass. Several recent studies have exploited this connection by formulating sampling as a dynamical transport problem governed by the continuity or Fokker--Planck equation and employing neural partial differential equation (PDE) solvers to learn the associated probability flows~\cite{mate2023learning,sun2024dynamical,hagemann2025sampling}. These studies have demonstrated the potential of leveraging physical governing equations to construct generative samplers, particularly for distributions specified through unnormalized densities. However, the PINN-based formulation employing the terminal log-density condition~\cite{sun2024dynamical} requires the unknown normalization constant to be explicitly learned, introducing an additional modeling task when extended to parameterized families of distributions. Moreover, extending this formulation to the sample-based scenario would require prior estimation of the target density from empirical samples, which is particularly challenging in high-dimensional spaces.

In the present work, we formulate probability transport as an inverse problem governed by the continuity equation, with the score of the target distribution serving as the terminal condition. This formulation eliminates the need to explicitly learn the normalization constant and allows the target score to be estimated directly from empirical samples without reconstructing the underlying PDF beforehand, thereby accommodating both scenarios within a unified mathematical framework. Physics-informed neural networks (PINNs)~\cite{raissi2019physics,karniadakis2021physics} are employed to jointly learn the transport velocity field and the evolving log-density as in \cite{sun2024dynamical}. Once trained, the resulting model enables sample generation through the learned probability flow and direct estimation of the normalized target PDF without numerical integration along transport trajectories for density evaluation. Furthermore, the invariance of the terminal score to the normalization constant facilitates the extension to amortized sampling and density estimation for parameterized families of distributions without separately learning the parameter-dependent normalization constants.

The main contributions of the present work are summarized as follows:

(1) We develop a unified framework for generative sampling and probability density estimation that accommodates both unnormalized target densities and empirical samples. The key innovation lies in employing the terminal score condition, which eliminates the need for explicit estimation of the normalization constant in the first scenario and prior reconstruction of the target density in the second. By jointly learning the transport velocity field and the log-density through the continuity equation, the proposed framework provides complementary particle-based and continuous-density representations of the target distribution, offering flexibility in downstream scientific computations.

(2) We extend the proposed framework to parameterized families of probability distributions, enabling a single pre-trained model to perform amortized sampling and density estimation for different target distributions within a prescribed parameter range without additional training for each distribution. In particular, the terminal score formulation eliminates the need to separately parameterize and learn the dependence of the normalization constant on the distribution parameters.

(3) We systematically evaluate the proposed framework using a series of benchmark distributions and representative scientific computing problems, including nonequilibrium molecular velocity generation in DSMC simulations and Bayesian posterior inference. Particular attention is devoted to assessing the accuracy of both sample generation and density estimation, as well as investigating the capabilities and limitations of the proposed framework for higher-dimensional distributions.

The remainder of this paper is organized as follows. Section 2 presents the unified inverse problem formulation and the corresponding PINN-based computational framework. Section 3 presents numerical experiments involving sampling from unnormalized densities, sample-based generation, Bayesian posterior inference, and amortized sampling for parameterized distributions. Finally, Section 4 summarizes the main findings and discusses potential extensions of the present work.

\section{Methodology}
\label{sec:methodology}

\subsection{ODE-based probability flows}
We consider two specific scenarios in this work: (1) generating samples from an unnormalized probability density function, and (2) generating new samples given samples from a hidden distribution. Meanwhile, we would like to estimate the probability density function in each scenario. 
 
We now introduce a probability flow formulation based on an ordinary differential equation (ODE), as in flow matching~\cite{lipman2023flow,liu2023flow,boffi2023probability}. Let $\rho_0(\bm{x})$ be a base
distribution on $\mathbb{R}^d$ that is easy to sample from, e.g., the standard Gaussian $\mathcal{N}(\bm{0}, \bm I_d)$, where $\bm I_d$ denotes the $d\times d$ identity matrix, and let $\rho^*(\bm{x})$ denote the target distribution to sample from. We seek a time-dependent velocity field $\bm{v}\colon\mathbb{R}^d\times[0,1]\to\mathbb{R}^d$ such that the ordinary differential equation
\begin{align}
\label{eq:pflow}
\frac{d \bm{X}_t}{dt} = \bm{v}(\bm{X}_t, t), \quad \bm{X}_0 \sim \rho_0, ~ t \in [0, 1],
\end{align}
transports samples from $\rho_0$ at $t=0$ to those from $\rho^*$ at $t=1$.

As for the density of the samples, the evolution of the time-dependent marginal $\rho(\bm{x}, t)$ induced by  Eq.~\eqref{eq:pflow} is governed by the continuity equation \cite{boffi2023probability}
\begin{align}
\label{eq:continuity}
\partial_t \rho(\bm{x}, t) + \nabla \cdot \big( \bm{v}(\bm{x}, t) \rho(\bm{x}, t) \big) = 0,~t \in [0, 1],
\end{align}
subject to the following initial and terminal conditions
\begin{align}
\label{eq:bc}
\rho(\bm{x}, 0) = \rho_0(\bm{x}), \qquad \rho(\bm{x}, 1) = \rho^*(\bm{x}).
\end{align}
Equations~\eqref{eq:continuity}--\eqref{eq:bc} define an \emph{inverse problem}: given the initial and terminal densities, determine the velocity field $\bm{v}$ that achieves the prescribed transport. Once $\bm{v}$ is determined, sampling from $\rho^*$ reduces to drawing initial conditions $\bm{X}_0 \sim \rho_0$ and integrating  Eq.~\eqref{eq:pflow} to $t=1$, as in flow matching \cite{lipman2023flow,liu2023flow,boffi2023probability}.




For the aforementioned inverse PDE problem, directly solving for $\rho(\bm{x}, t)$ is challenging in high dimensions, where the density values in general span several orders of magnitude.  We therefore introduce the following logarithmic transformation
\begin{align}
\label{eq:log_def}
q(\bm{x}, t) := \log \rho(\bm{x}, t),
\end{align}
which maps the density to a more tractable scale. Substituting the above equation into  Eq.~\eqref{eq:continuity} yields the log-density continuity equation
\begin{align}
\label{eq:log_continuity}
\partial_t q(\bm{x}, t) + \nabla \cdot \bm{v}(\bm{x}, t) + \bm{v}(\bm{x}, t) \cdot \nabla q(\bm{x}, t) = 0,
\end{align}
with the initial condition $q(\bm{x},0)=q_0(\bm{x}):=\log\rho_0(\bm{x})$ and the terminal condition $q(\bm{x},1)=\log\rho^*(\bm{x})$. 

For the first scenario, the target density is known  up to a normalization constant, as commonly encountered in statistical physics and Bayesian inference. Let $\widetilde{\rho}^*(\bm{x})$ denote the known unnormalized density, and let $\rho^*(\bm{x})=\widetilde{\rho}^*(\bm{x})/Z$ be the normalized target density, where
\[
    Z=\int_{\mathbb{R}^d}
    \widetilde{\rho}^*(\bm{x})\,\mathrm{d}\bm{x}.
\]
Since $Z$ is challenging to estimate, the terminal density condition $\rho(\bm{x},1)=\rho^*(\bm{x})$ is not readily available. However, the score of the target distribution can be evaluated directly from its unnormalized density as
\begin{equation}
    \bm{s}^*(\bm{x})
    :=
    \nabla\log\rho^*(\bm{x})
    =
    \nabla\log\widetilde{\rho}^*(\bm{x}),
    \label{eq:score_def}
\end{equation}
since it is invariant to the normalization constant. We therefore impose the terminal score condition $\nabla q(\bm{x},1)=\bm{s}^*(\bm{x})$ in place of the terminal density condition. For a strictly positive target density on $\mathbb{R}^d$, exact satisfaction of the terminal score condition implies
\[
    q(\bm{x},1)
    =
    \log\widetilde{\rho}^*(\bm{x})+C,
\]
where $C$ is independent of $\bm{x}$. Since the continuity equation~\eqref{eq:continuity} preserves the unit probability mass under suitable decay conditions, it follows that $C=-\log Z$ and hence $\rho(\bm{x},1)=\rho^*(\bm{x})$. We therefore replace the terminal density condition with the terminal score condition, avoiding explicit evaluation of $Z$. Although the terminal density is uniquely determined under these conditions, the transport velocity field is generally non-unique, as discussed in Sec.~\ref{sec:existence}.

We proceed to the second scenario where only a finite set of samples $\{\bm{x}^{(k)}\}_{k=1}^{N}$ is available from the underlying target distribution $\rho^*$. We first follow \cite{nowozin2016f,hyvarinen2005estimation,vincent2011connection} to estimate the score function $\bm{s}^*$ from data using a variational formulation of the Fisher divergence. Let $\bm{s}(\cdot; \bm{\theta}_s)$ denote a parameterized model approximating the target score. The Fisher divergence can then be expressed as \cite{nowozin2016f,hyvarinen2005estimation,vincent2011connection}
\begin{align}
\label{eq:fisher}
\mathcal{J}(\bm{\theta}_s) = \frac{1}{2}\int \big\| \bm{s}(\bm{x}; \bm{\theta}_s) - \nabla \log \rho^*(\bm{x}) \big\|^2 \, \rho^*(\bm{x}) \, \mathrm{d}\bm{x},
\end{align}
which, under suitable regularity and boundary conditions, admits, via integration by parts \cite{nowozin2016f,hyvarinen2005estimation,vincent2011connection}, the equivalent expression
\begin{align}
\label{eq:fisher_variational}
\mathcal{J}(\bm{\theta}_s) = \mathbb{E}_{\bm{x} \sim \rho^*} \left[
\frac{1}{2} \|\bm{s}(\bm{x}; \bm{\theta}_s)\|^2 + \nabla \cdot \bm{s}(\bm{x}; \bm{\theta}_s)
\right] + \text{const}.
\end{align}
This expression can be approximated empirically using the available samples. Minimizing the resulting empirical objective yields the estimated score $\hat{\bm{s}}^*(\bm{x}) :=\bm{s} (\bm{x};\widehat{\bm{\theta}}_s)$, where $\widehat{\bm{\theta}}_s$ denotes the optimized network parameters.


We now formulate the inverse problem described by Eq.~\eqref{eq:log_continuity} in a unified manner for both scenarios. 
We seek the log-density  $q(\bm{x},t)$ and the transport velocity field $\bm{v}(\bm{x},t)$ that satisfy Eq.~\eqref{eq:log_continuity}, subject to the initial condition $q(\bm{x},0)=q_0(\bm{x})$ and the terminal score condition
{$\nabla q(\bm{x},1)=\bm{s}_1(\bm{x})$}. {Specifically, the prescribed terminal score is expressed as}
\begin{equation}
\label{eq:terminal_score}
\bm{s}_1(\bm{x})
:=
\begin{cases}
    \bm{s}^*(\bm{x}), & \text{in the first scenario},\\
    \hat{\bm{s}}^*(\bm{x}), & \text{in the second scenario}.
\end{cases}
\end{equation}
{The only distinction between the two scenarios lies in how the terminal score is obtained: it is evaluated directly from the unnormalized target density using Eq.~\eqref{eq:score_def} in the first scenario, or estimated from the available samples using Eq.~\eqref{eq:fisher_variational} in the second scenario.}
Further, the case where the normalized target density is explicitly known can be treated as a special case of the first scenario and is therefore not discussed separately.

Once the inverse problem is solved, the resulting velocity field $\bm{v}(\bm{x},t)$ enables sample generation from the target distribution by integrating Eq.~\eqref{eq:pflow} from $t=0$ to $t=1$, starting with samples drawn from the base distribution $\rho_0(\bm{x})$. Meanwhile, the solution for the log-density at $t=1$ provides a direct estimate of the normalized target probability density, i.e., $\rho^*(\bm{x})\approx\exp(q(\bm{x},1))$. The unified formulation thus enables both generative sampling and direct probability density estimation, regardless of whether the target distribution is specified through an unnormalized density or empirical samples.


\subsection{Learning probability flows from physics via PINNs}
\begin{figure}[!htb]
    \centering
    \includegraphics[width=\textwidth]{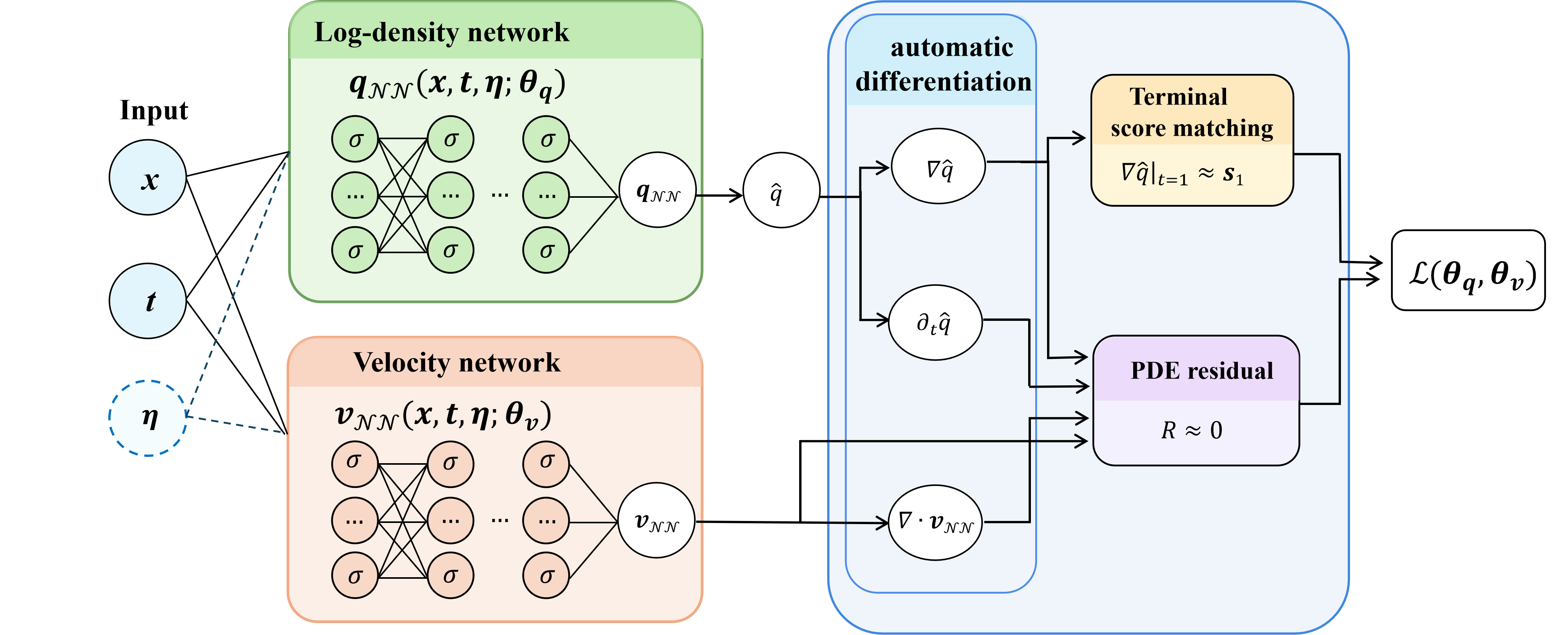}
    \caption{\label{fig:pinn_architecture} 
        Schematic of the PINN architecture for jointly learning the log-density and the transport velocity field.  Two neural networks parameterize the log-density correction  $q_{\mathcal{NN}}(\bm{x},t;\bm{\theta}_q)$ and the velocity field $\bm{v}_{\mathcal{NN}}(\bm{x},t;\bm{\theta}_v)$, respectively. $\hat{q}$ denotes the hard-constrained log-density defined in Eq.~\eqref{eq:hard_constraint}. Automatic differentiation provides the derivatives required to construct the PDE residual and terminal score-matching losses, which jointly define the training objective  in Eq.~\eqref{eq:pinn_loss}. The dashed blue lines indicate the optional input $\bm{\eta}$, which represents the distribution parameters for parameterized families of target distributions and is omitted when learning a fixed target distribution. Here, $\sigma$ denotes the activation function. }
\end{figure}

PINNs have been widely employed for solving inverse PDE problems. Recent studies have also shown promising progress in solving high-dimensional PDE problems using PINNs \cite{hu2024tackling, hu2024hutchinson}.  In the present study, we utilize PINNs as the backbone for solving the aforementioned inverse PDE problem. Specifically, we use a scalar-valued network $q_{\mathcal{NN}}(\bm{x},t;\bm{\theta}_q)$ and a vector-valued network $\bm{v}_{\mathcal{NN}}(\bm{x},t;\bm{\theta}_v)$ to parameterize the log-density and the velocity field, respectively, where $\bm{\theta}_q$ and $\bm{\theta}_v$ denote their corresponding trainable parameters. To strictly enforce the initial condition, we approximate the log-density via \(\hat q\) through the following hard-constrained parameterization:
\begin{align}
\label{eq:hard_constraint}
\hat{q}(\bm{x}, t; \bm{\theta}_q) = t q_{\mathcal{NN}}(\bm{x}, t; \bm{\theta}_q) + q_0(\bm{x}),
\end{align}
which ensures $\hat{q}(\bm{x}, 0) = q_0(\bm{x})$ by construction. The governing equation in Eq.~\eqref{eq:log_continuity} is then encoded into the networks via automatic differentiation (AD), as in standard PINNs; see Fig.~\ref{fig:pinn_architecture}.

The parameters of the two networks are  optimized by minimizing the following composite loss function:
\begin{align}
\label{eq:pinn_loss}
\mathcal{L}(\bm{\theta}_q, \bm{\theta}_v) = 
\frac{1}{N_{\text{eq}}} \sum_{i=1}^{N_{\text{eq}}} \big[ R(\bm{x}_i, t_i) \big]^2
+ \frac{\lambda}{N_1} \sum_{j=1}^{N_1} \big\| \nabla \hat{q}(\bm{x}_j, 1; \bm{\theta}_q) - \bm{s}_1(\bm{x}_j) \big\|^2_2,
\end{align}
where the PDE residual is
\begin{align}
\label{eq:residual}
R(\bm{x}, t) = \partial_t \hat{q} + \nabla \cdot \bm{v}_{\mathcal{NN}} + \bm{v}_{\mathcal{NN}} \cdot \nabla \hat{q},
\end{align}
$\{(\bm{x}_i, t_i)\}_{i=1}^{N_{\text{eq}}}$ are collocation points sampled from the spatiotemporal domain, $\{\bm{x}_j\}_{j=1}^{N_1}$ are points at the terminal time $t=1$, and $\lambda > 0$ is the weight for balancing the two loss components.  As the PINN starts from a normalized base density and enforces the log-density continuity equation, normalization is preserved when the equation is exactly satisfied under suitable boundary conditions. In practice, the normalization of the learned density is only approximate due to training and generalization errors. 

After training, we can obtain samples by drawing $\bm{X}_0 \sim \rho_0$ and then solving
\begin{align}
\label{eq:sampling_ode}
\frac{\mathrm{d}\bm{X}_t}{\mathrm{d}t}=\bm{v}_{\mathcal{NN}}(\bm{X}_t,t;\bm{\theta}_v),\quad t\in[0,1],
\end{align}
using a numerical ODE integrator. Further, in both scenarios, the learned density $\hat{\rho}(\bm{x},1)=\exp[\hat{q}(\bm{x},1)]$ provides a direct estimate of the normalized target density $\rho^*(\bm{x})$.

We further examine the consistency between the learned density and the distribution of the generated samples. Let $\rho_{\bm{\theta}_v}(\bm{x},t)$ denote the probability density induced by the learned velocity field through exact integration of Eq.~\eqref{eq:sampling_ode}. Along a transport trajectory $\bm{X}_t$, the evolution of its log-density satisfies
\begin{equation}
    \frac{\mathrm{d}}{\mathrm{d}t}\log\rho_{\bm{\theta}_v}(\bm{X}_t,t)
    =-\nabla\cdot\bm{v}_{\mathcal{NN}}(\bm{X}_t,t;\bm{\theta}_v).
\end{equation}
Meanwhile, according to the definition of the PDE residual in Eq.~\eqref{eq:residual}, we have
\begin{equation}
    \frac{\mathrm{d}}{\mathrm{d}t}\hat{q}(\bm{X}_t,t;\bm{\theta}_q)
    =-\nabla\cdot\bm{v}_{\mathcal{NN}}(\bm{X}_t,t;\bm{\theta}_v)
    +R(\bm{X}_t,t).
\end{equation}
Since both log-densities satisfy the same initial condition, subtracting the above two equations and integrating over $t\in[0,1]$ yields
\begin{equation}
    \hat{q}(\bm{X}_1,1;\bm{\theta}_q)
    -\log\rho_{\bm{\theta}_v}(\bm{X}_1,1)
    =\int_0^1 R(\bm{X}_t,t)\,\mathrm{d}t.
\end{equation}
This identity shows that, although the log-density and velocity field are parameterized by two separate neural networks, exact satisfaction of the governing equation ensures consistency between the two representations. In practice, their discrepancy in the log-density is determined by the accumulated PDE residual along the learned transport trajectories. This observation also motivates the use of trajectory-based collocation points \cite{hu2025score} for PDE residual evaluation, particularly in high-dimensional problems, as will be investigated in Sec.~\ref{sec:bayesian}.

We now discuss the applicability of the above framework to amortized sampling for parameterized families of target distributions $\rho^*(\bm{x};\bm{\eta})$, where $\bm{\eta}$ denotes the distribution parameters. As illustrated in Fig.~\ref{fig:pinn_architecture}, $\bm{\eta}$ can be supplied as an additional input to both neural networks, yielding $q_{\mathcal{NN}}(\bm{x},t,\bm{\eta};\bm{\theta}_q)$ and $\bm{v}_{\mathcal{NN}}(\bm{x},t,\bm{\eta};\bm{\theta}_v)$. The governing equation and the loss formulation remain unchanged in form, with spatial and temporal derivatives evaluated at fixed $\bm{\eta}$ and the terminal score given by $\bm{s}_1(\bm{x};\bm{\eta})$. By jointly sampling the collocation points and distribution parameters during training, a single model can be trained to perform amortized sampling and density estimation across a prescribed parameter space without retraining for each target distribution. The effectiveness of this extension will be demonstrated in Sec.~\ref{sec:pre-trained} using the example of a parameterized family of Boltzmann distributions.

We note that an important distinction between the present method and the PINN-based sampling approach developed in \cite{sun2024dynamical} lies in the treatment of the terminal condition. The formulation based on the terminal log-density condition in \cite{sun2024dynamical} requires the unknown normalization constant to be explicitly parameterized and learned during training. In contrast, by employing the terminal score condition, the present method eliminates the normalization constant from the inverse problem formulation. This distinction is particularly important for amortized learning, where the normalization constant varies with the distribution parameters and would otherwise require an additional model to represent this dependence. Moreover, extending the terminal log-density formulation to the sample-based scenario would require an intermediate estimation of the target PDF from empirical samples, which is particularly challenging in high-dimensional spaces. The present formulation instead allows the target score to be learned directly from empirical samples via score matching, without explicitly estimating the underlying PDF beforehand. These features, together with the joint learning of the transport velocity field and the evolving log-density, enable a unified treatment of generative sampling and direct probability density estimation, including their amortized counterparts.

\subsection{Existence and non-uniqueness of the transport velocity field}
\label{sec:existence}

Before solving the inverse problem formulated above, we briefly 
discuss the existence and non-uniqueness of the transport velocity 
field. According to optimal transport theory~\cite{villani2009optimal}, 
if the base distribution is absolutely continuous and both the base 
and target distributions have finite second moments, there exists 
a transport between the two distributions that can be described 
by a velocity field satisfying the continuity equation in a weak 
sense. These conditions are satisfied by the standard Gaussian 
base distribution and a broad class of target distributions. 
We note, however, that the existence of such a velocity field 
does not necessarily imply its smoothness or accurate 
approximation by a neural network.

The transport velocity field is generally non-unique, even if the entire density evolution $\rho(\bm{x},t)$ is known exactly. Specifically, if $\bm{v}$ satisfies  Eq.~\eqref{eq:continuity}, then the perturbed velocity field 
$\widetilde{\bm{v}}=\bm{v}+\bm{w}$ generates the same density 
evolution provided that
\begin{equation}
    \nabla\cdot
    \big(
        \bm{w}(\bm{x},t) \rho(\bm{x},t)
    \big)
    =0,
    \label{eq:weighted_div_free}
\end{equation}
with the additional flux $\rho\bm{w}$ satisfying the corresponding 
boundary or decay conditions.  Nontrivial perturbations 
satisfying this condition generally exist in dimensions $d\geq2$. 
Consequently, the velocity field obtained by solving the inverse 
problem may depend on the network parameterization, initialization, 
and optimization procedure.

We emphasize that the non-uniqueness of the transport velocity 
field is not a fundamental issue in the present work, since our 
objective is to recover the target distribution rather than 
identify a particular transport process. Nevertheless, the 
non-uniqueness motivates the introduction of regularization to 
facilitate the numerical solution of the inverse problem. 
Inspired by the kinetic-energy minimization principle in optimal 
transport theory~\cite{villani2009optimal}, we may introduce a 
velocity-norm penalty to favor transport velocity fields with 
smaller magnitudes. Specifically, the training objective can be 
modified as
\begin{align}
\label{eq:regularized_loss}
\mathcal{L}_{\mathrm{total}}(\bm{\theta}_q,\bm{\theta}_v)
=&\
\frac{1}{N_{\text{eq}}}
\sum_{i=1}^{N_{\text{eq}}}
\big[R(\bm{x}_i,t_i)\big]^2
+
\frac{\lambda}{N_1}
\sum_{j=1}^{N_1}
\left\|
\nabla\hat q
(\bm{x}_j,1;\bm{\theta}_q)
-
\bm{s}_1(\bm{x}_j)
\right\|^2
\nonumber\\
&+
\frac{\lambda_{\mathrm{kin}}}{N_{\text{eq}}}
\sum_{i=1}^{N_{\text{eq}}}
\frac{1}{2}
\left\|
\bm{v}_{\mathcal{NN}}
(\bm{x}_i,t_i;\bm{\theta}_v)
\right\|^2,
\end{align}
where $\lambda_{\mathrm{kin}}\geq0$ controls the strength of 
the regularization. For simplicity, the velocity-norm penalty 
is evaluated at the same collocation points as the PDE residual. 
Unlike the density-weighted kinetic energy in optimal transport, 
the present regularization penalizes the velocity magnitude 
under the collocation-point distribution. It is introduced 
for computational purposes rather than to enforce a unique 
or optimal transport solution. In practice, the implicit bias of neural networks and their optimization may also favor relatively regular transport velocity fields. As demonstrated in \ref{app:velocity_nonuniqueness}, introducing the explicit velocity-norm penalty does not improve sampling accuracy in the tested example. We therefore set $\lambda_{\mathrm{kin}}=0$ in the main numerical experiments.

\section{Results and discussion}
\label{sec:experiments}

In this section, we evaluate the proposed method in four settings: sampling from unnormalized target densities, sample-based generation, Bayesian posterior inference, and amortized sampling and density estimation. Throughout the numerical experiments, we use the standard Gaussian distribution $\rho_0=\mathcal{N}(\bm{0},\bm{I}_d)$ as the base distribution for the learned probability flows. Unless otherwise specified, samples from the learned probability flows are generated using the classical fourth-order Runge--Kutta (RK4) method with four uniform time steps over $[0,1]$. General implementation details are provided in~\ref{app:pinn_implementation}.

To assess the accuracy of the proposed method, we compute the relative $L_2$ error for the quantity of interest $f$, defined as
\begin{equation}
    E_f=\frac{\|\hat f-f^*\|_2}{\|f^*\|_2},
    \label{eq:relative_error}
\end{equation}
where $\|\cdot\|_2$ denotes the $L_2$ norm, and $\hat f$ and $f^*$ denote the estimated and reference quantities, respectively. When the reference quantity is zero or sufficiently close to zero, we instead report the absolute error, i.e., $E_f=|\hat f-f^*|$, to avoid division by zero. We also evaluate the integrated mass of the learned density without post-processing normalization,
\begin{equation}
    M_\rho =
    \int_{\Omega_{\mathrm{eval}}}
    \hat{\rho}(\bm{x},1)\,\mathrm{d}\bm{x},
    \label{eq:density_mass}
\end{equation}
where $\Omega_{\mathrm{eval}}$ denotes the evaluation domain.


\subsection{Sampling from unnormalized target densities}
\label{sec:density_based}

We first consider cases with unnormalized target densities, in which the scores can be evaluated without computing the normalization constants. Gaussian mixtures and an asymmetric Boltzmann distribution are used to examine the recovery of multimodal distributions. We then consider a nonequilibrium maximum-entropy velocity distribution and assess the use of generated samples as inflow boundary data in a truncated DSMC simulation.

\subsubsection{One-dimensional Gaussian mixtures}
\label{sec:exp_gmm_1d}

We first test three one-dimensional Gaussian mixture targets specified by the following unnormalized density functions:

\begin{equation}
\begin{aligned}
\widetilde{\rho}_1^*(x)
&=
2\mathcal{N}(x;-2,0.8^2)
+
2\mathcal{N}(x;2,1.2^2),\\
\widetilde{\rho}_2^*(x)
&=
1.6\mathcal{N}(x;-3,0.8^2)
+
1.2\mathcal{N}(x;1,1^2)
+
1.2\mathcal{N}(x;4,0.8^2),\\
\widetilde{\rho}_3^*(x)
&=
3.2\mathcal{N}(x;-4,0.5^2)
+
0.8\mathcal{N}(x;4,0.5^2).
\end{aligned}
\label{eq:gmm_1d_density}
\end{equation}
Here, $\mathcal{N}(x;\mu,\sigma^2)$ denotes the Gaussian probability density with mean $\mu$ and variance $\sigma^2$. The corresponding normalized target densities are $\rho_i^*(x)=\widetilde{\rho}_i^*(x)/Z_i$, with $Z_i=4$ for all three cases. These normalization constants are not used to construct the terminal score constraints.

The three targets are chosen to examine different aspects of velocity field learning. The first is an equal-weight bimodal mixture with unequal component variances, testing whether the learned flow can correctly distribute probability mass between modes of different widths. The second is a three-component mixture with unequal mixing weights and partially overlapping components, posing a more challenging density reconstruction problem. The third is a strongly asymmetric bimodal mixture with a $4:1$ weight ratio and widely separated means ($\Delta\mu=8$), testing the ability to preserve unequal modal probabilities during transport.

\begin{figure}[!htb]
    \centering
    \includegraphics[width=\linewidth]{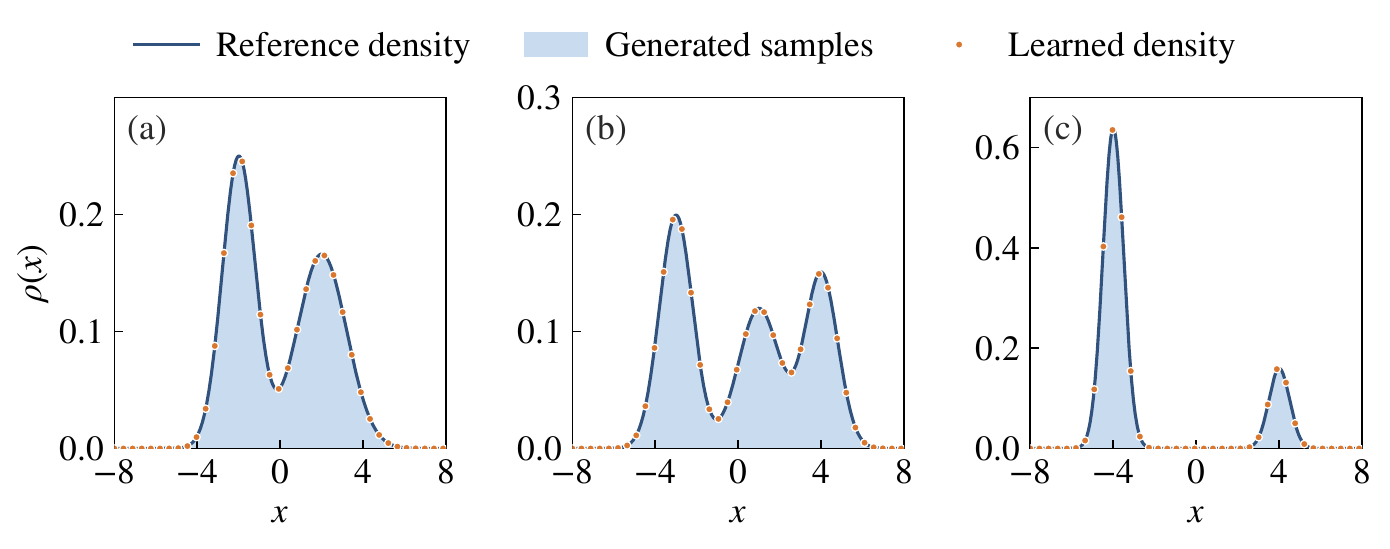}
    \caption{
Sample generation and density estimation for one-dimensional Gaussian mixtures specified by unnormalized densities. The light-blue histograms show the density histograms of $10^5$ generated samples, the orange markers denote the learned densities $\hat{\rho}(x,1)$, and the dark-blue solid curves represent the normalized reference densities $\rho^*(x)$. Panels (a)--(c) correspond to the three target distributions in Eq.~\eqref{eq:gmm_1d_density}, respectively.
}
    \label{fig:1d_pdf}
\end{figure}

After training, we generate $10^5$ samples using the learned velocity field from PINNs for each target distribution. As shown in Fig.~\ref{fig:1d_pdf}, both the generated sample histograms and the learned densities $\hat{\rho}(x,1)$ agree well with the normalized reference densities, including the third target, where the two modes are widely separated and have highly imbalanced weights. These results demonstrate that the proposed method can recover multimodal target distributions without using their normalization constants during training.

\subsubsection{Two-dimensional Boltzmann distribution}
\label{sec:exp_boltz}

\begin{figure}[!htb]
    \centering
    \includegraphics[width=\textwidth]{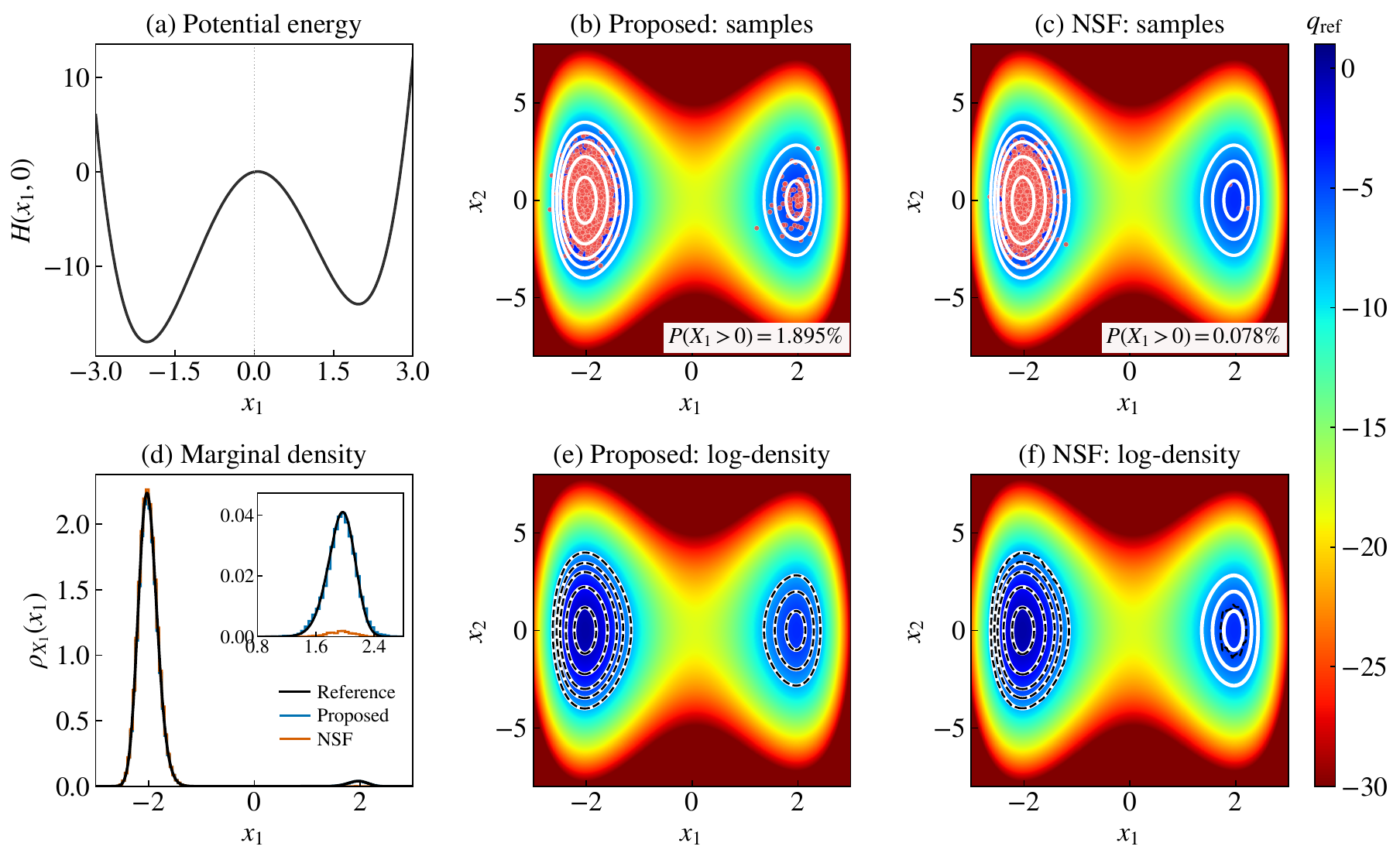}
    \caption{ Sample generation and density estimation for the two-dimensional Boltzmann distribution. (a) Potential-energy profile $H(x_1,0)$. (b,c) Samples generated by the proposed method and NSF, respectively, with the indicated probabilities $P_R=\mathbb{P}(X_1>0)$ estimated from $10^6$ generated samples. (d) Sample-based marginal densities of $X_1$ compared with the reference marginal density, with an enlarged view of the right mode. (e,f) Comparison of reference and model log-density contours for the proposed method and NSF, respectively. White solid lines in (b), (c), (e), and (f) denote the reference log-density contours, while black dashed lines in (e) and (f) denote the model log-density contours. The colored backgrounds in (b), (c), (e), and (f) represent the reference log-density $q_{\mathrm{ref}}=\log\rho^*$.}
    \label{fig:boltzmann}
\end{figure}

We next consider an asymmetric bimodal Boltzmann distribution specified by
\begin{equation}
    \rho^*(\bm{x}) \propto \exp[-H(\bm{x})],
    \qquad \bm{x}=(x_1,x_2)\in\mathbb{R}^2,
\end{equation}
where the potential energy is adapted from the double-well potential in \cite{noe2019boltzmann}:
\begin{equation}
    H(x_1,x_2)=x_1^4-8x_1^2+x_1+\frac12x_2^2.
    \label{eq:boltzmann_potential}
\end{equation}
The two wells have different depths, as shown in Fig.~\ref{fig:boltzmann}(a), with only $1.890\%$ of the probability mass in the right half-plane ($x_1>0$), which is challenging for both sampling and density estimation. The objective is to simultaneously sample from the unnormalized distribution and estimate its density.

In this particular case, we use $\Omega=[-3,3]\times[-8,8]$ as the computational domain for PINN training and density evaluation. The reference log-density is given by $q_{\mathrm{ref}}(\bm{x})=-H(\bm{x})-\log Z$, where $\log Z\approx18.128$ is obtained by numerical quadrature and is not used during training. For comparison, we also test the performance of three normalizing flow (NF) models for the same problem: RealNVP~\cite{dinh2017density}, inverse autoregressive flow (IAF)~\cite{kingma2016improved}, and neural spline flow (NSF)~\cite{durkan2019neural}. All three NF models are trained by minimizing the reverse Kullback--Leibler (KL) divergence via the unnormalized target density, without target samples or temperature annealing. Implementation details are provided in~\ref{app:nf_details}. After training, $10^6$ samples are generated using each method. The model densities are obtained directly from the trained PINN for the proposed method and through the change-of-variables formula for the NF models.

\begin{table}[!htb]
    \centering
    \caption{Sample generation and density estimation errors for the two-dimensional Boltzmann distribution. Here, $E_\mu$, $E_\Sigma$, and $E_R$ denote the errors in the mean vector, covariance matrix, and right-half-plane probability $P_R=\mathbb{P}(X_1>0)$, respectively, evaluated using $10^6$ generated samples. $E_\rho$ denotes the density error over $[-3,3]\times[-8,8]$.}
    \label{tab:boltzmann_comparison}
    \small
    \begin{tabular}{lcccc}
        \toprule
        & \multicolumn{3}{c}{Generated samples}
        & Learned density \\
        \cmidrule(lr){2-4}
        \cmidrule(lr){5-5}
        Method & $E_\mu$ & $E_\Sigma$ & $E_R$ & $E_\rho$ \\
        \midrule
        RealNVP  & 3.799\% & 27.530\% & 100.000\% & 2.694\% \\
        IAF      & 3.841\% & 27.512\% & 100.000\% & 2.590\% \\
        NSF      & 3.762\% & 26.363\% & 95.863\%  & 2.892\% \\
        Proposed & \textbf{0.040\%} & \textbf{0.203\%}
                 & \textbf{0.249\%} & \textbf{0.276\%} \\
        \bottomrule
    \end{tabular}
\end{table}

The results obtained using the four models are summarized in Table~\ref{tab:boltzmann_comparison}. The proposed method achieves errors approximately one order of magnitude or more lower than those of the three NF models in estimating the mean and covariance from the generated samples, as well as the probability density itself. To further assess the capability of the four models to recover the low-probability mode, we compare their accuracy in estimating the probability mass in the right half-plane ($x_1>0$), where both sampling and density estimation are particularly challenging. The proposed method achieves a relative error of only $0.249\%$ in estimating this probability mass, whereas the corresponding errors for all three NF models exceed $95\%$. These results demonstrate the effectiveness of the proposed method in capturing the low-probability mode of the strongly asymmetric bimodal distribution.

We then present the generated samples and estimated probability densities in Fig.~\ref{fig:boltzmann}. Since the three NF models exhibit similar performance in this particular case, we present only the results obtained using NSF as a representative NF model. As shown, although both the proposed method and NSF capture the dominant left mode, they differ markedly in their ability to recover the right mode. For the proposed method, $1.895\%$ of the generated samples lie in the right half-plane, which agrees closely with the reference value of $1.890\%$, whereas the corresponding fraction for NSF is only $0.078\%$. This discrepancy is particularly evident in the enlarged view of the marginal density in Fig.~\ref{fig:boltzmann}(d). A similar discrepancy is observed in the log-density contours shown in Fig.~\ref{fig:boltzmann}(e,f). While the proposed method closely reproduces the reference contours around both wells, NSF substantially underestimates the probability density in the right well.

The underrepresentation of the right mode observed in these experiments is consistent with the mode-seeking behavior of reverse KL minimization~\cite{noe2019boltzmann,nicoli2023detecting}. In reverse KL minimization, regions that are poorly represented by the current model contribute little to the training objective, even if they contain distinct modes of the target distribution. In contrast, the terminal score-matching loss in the present method is evaluated at independently prescribed collocation points rather than at samples generated by the learned model. This enables the model to incorporate information from low-probability regions of the target distribution during training, even when these regions are rarely visited by the learned probability flow.

\subsubsection{Sampling from a nonequilibrium velocity distribution in multiscale flow simulations}
\label{sec:dsmc_maxent_transport}

Multiscale gas flows involve the coexistence of continuum and rarefied flow regimes and can be simulated using hybrid Navier--Stokes (NS)--DSMC methods. Information exchange between the two solvers requires generating molecular velocities from macroscopic quantities (e.g., gas velocity and heat flux) provided by the NS solver and estimating macroscopic quantities from DSMC particles~\cite{schwartzentruber2006hybrid,schwartzentruber2007modular,stephani2013non,sadr2021coupling}. Maximum-entropy (MaxEnt) distributions enable the reconstruction of velocity distributions from prescribed macroscopic moments~\cite{sadr2020gaussian}. However, sampling from highly nonequilibrium distributions remains challenging, while moment estimation from finite particles suffers from statistical fluctuations. The proposed framework offers a means of addressing both challenges through generative sampling and direct moment evaluation using the learned density.

\begin{figure}[!htb]
    \centering
    \includegraphics[width=\textwidth]{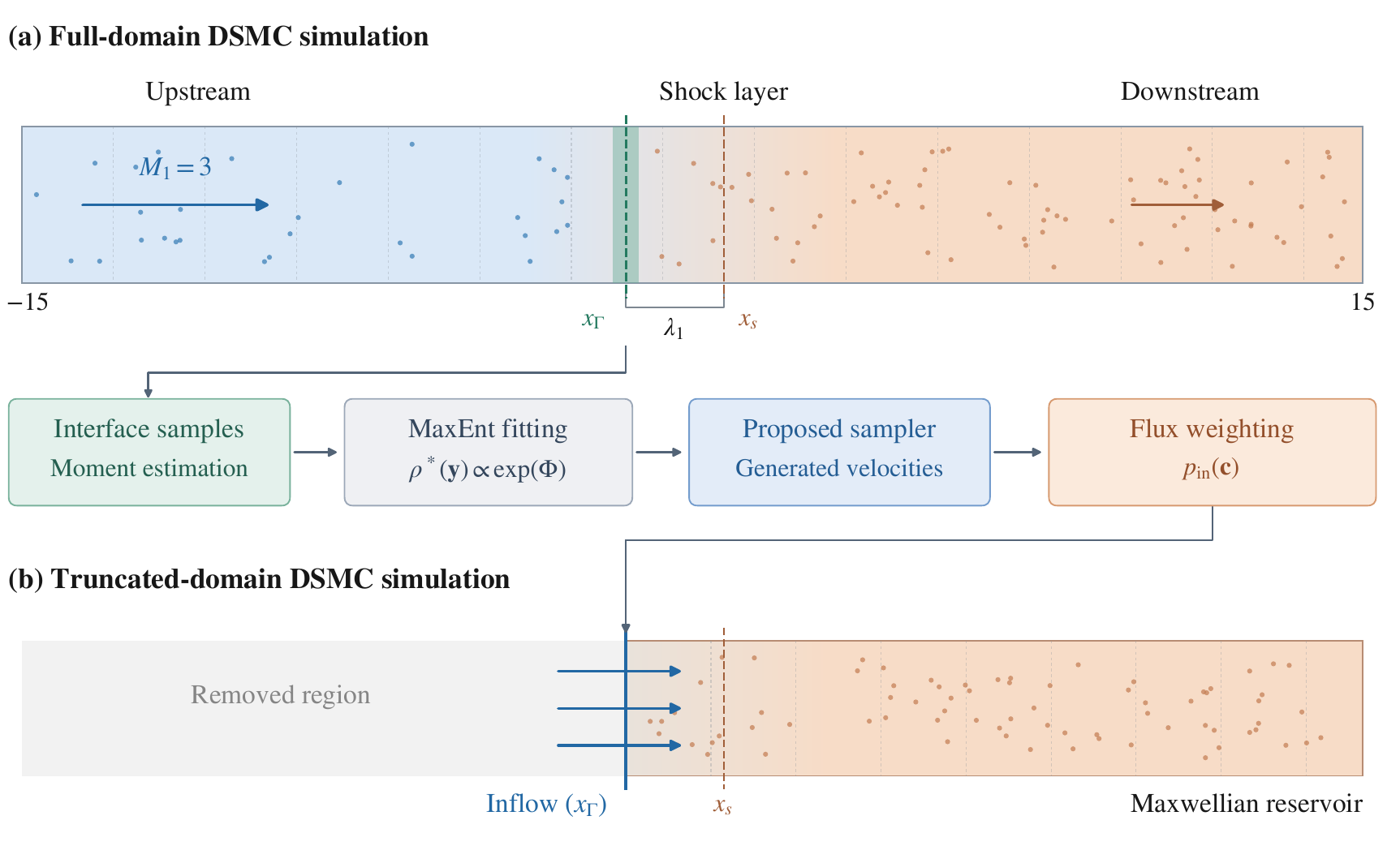}
    \caption{Schematic of the planar normal-shock configuration and inflow boundary coupling using the learned sampler. (a) Full-domain DSMC simulation with molecular velocity sampling and MaxEnt reconstruction at the interface $x_\Gamma=x_s-\lambda_1$. (b) Truncated-domain DSMC simulation with inflow velocities generated by the learned sampler and subjected to flux weighting. Here, $x_s$ denotes the shock center and $\lambda_1$ the upstream mean free path. The schematic is not drawn to scale.}
    \label{fig:dsmc_schematic}
\end{figure}

Here, we focus on sampling from  a nonequilibrium MaxEnt velocity distribution constructed from a DSMC simulation of a planar normal shock in argon gas at an upstream Mach number of $M_1=3$. The simulation employs the hard-sphere (HS) collision model and the no-time-counter (NTC) collision procedure~\cite{bird1994molecular}, with physical quantities nondimensionalized using the upstream equilibrium state. The physical parameters, reference scales, and DSMC configuration are detailed in~\ref{sec:appendix_dsmc}. As illustrated in Fig.~\ref{fig:dsmc_schematic}, the target distribution corresponds to the inflow interface of a truncated DSMC domain located one upstream mean free path ahead of the shock center. We assess the accuracy of moments evaluated from the learned density and the applicability of generated molecular velocities as inflow boundary data for DSMC simulations. 

We denote the dimensionless molecular velocity as $\bm{c}=(c_x,c_y,c_z)^{\mathsf T}$. To construct the target distribution, the molecular velocities are further centered by the local bulk velocity $u_{\Gamma}$ and scaled by the local thermal speed $\sqrt{T_{\Gamma}}$ in the adopted nondimensionalization{ ~\cite{bird1994molecular,sadr2020gaussian}}. The normalized velocity is defined as
\begin{equation}
    \bm{y}
    =
    (y_x,y_y,y_z)^{\mathsf T}
    =
    \frac{
        \bm{c}-(u_{\Gamma},0,0)^{\mathsf T}
    }{
        \sqrt{T_{\Gamma}}
    }.
    \label{eq:dsmc_velocity_standardization}
\end{equation}
{Following the maximum-entropy approach to velocity distribution reconstruction
~\cite{levermore1996moment, sadr2020gaussian}, we represent the resulting axisymmetric velocity distribution function (VDF) using a nine-parameter MaxEnt model}, specified up to a normalization constant:
\begin{equation}
    \rho^*(\bm{y})
    \propto
    \exp[\Phi(\bm{y};\bm{\theta})],
    \qquad \bm{y}\in\mathbb{R}^3,
    \label{eq:dsmc_maxent_pdf}
\end{equation}
where
\begin{equation}
\begin{aligned}
    \Phi(\bm{y};\bm{\theta})
    ={}&
    \theta_1\xi
    +\theta_2\xi^2
    +\theta_3\zeta
    +\theta_4\xi^3
    +\theta_5\xi\zeta \\
    &+\theta_6\xi^4
    +\theta_7\xi^2\zeta
    +\theta_8\zeta^2
    -\exp(\theta_9)r^6,
\end{aligned}
\label{eq:dsmc_maxent_potential}
\end{equation}
with the reduced coordinates defined as
\begin{equation}
    \xi=y_x,\qquad
    \zeta=y_y^2+y_z^2,\qquad
    r^2=\xi^2+\zeta.
    \label{eq:dsmc_reduced_coordinates}
\end{equation}
Here, $\xi$, $\zeta$, and $r^2$ represent the dimensionless streamwise velocity, squared transverse speed, and squared total speed, respectively. The negative sixth-order term ensures the integrability of the resulting density. The parameters $\bm{\theta}$ are determined by matching the nine axisymmetric moments of the MaxEnt model to those estimated from the DSMC interface samples{ ~\cite{sadr2020gaussian,sadr2021coupling}}. Note that the higher-order terms in Eq.~\eqref{eq:dsmc_maxent_potential} account for streamwise asymmetry, non-Gaussian velocity statistics, and streamwise-transverse coupling. At the inflow interface, the temperature anisotropy $T_{xx}\neq T_\perp$, where $T_{xx}$ and $T_\perp$ denote the streamwise and transverse temperatures, respectively, and the nonzero heat flux $q_x$ reflect the nonequilibrium nature of the target VDF. The fitted MaxEnt parameters are provided in~\ref{sec:appendix_dsmc}. With the parameters prescribed, the target score $\bm{s}^*(\bm{y})=\nabla_{\bm{y}}\Phi(\bm{y};\bm{\theta})$ can be evaluated without computing the normalization constant.

\begin{table}[htbp]
    \centering
    \caption{Computational errors for the moments estimated based on the generated samples and learned density relative to the reference MaxEnt distribution. Here, $\xi=y_x$ denotes the dimensionless streamwise velocity, $\zeta=y_y^2+y_z^2$ the squared transverse speed, $r^2=\xi^2+\zeta$ the squared total speed, and $\langle\cdot\rangle$ the expectation. Sample moments are estimated from $N$ samples generated using four RK4 steps. Learned-density moments are evaluated by integration over $[-8,8]^3$ without post-processing normalization.}
    \label{tab:m9_transport_moment_errors}
    \small
    \setlength{\tabcolsep}{7pt}
    \renewcommand{\arraystretch}{1.15}
    \begin{tabular}{lccccc}
        \toprule
        & \multicolumn{4}{c}{Generated samples} & Learned density \\
        \cmidrule(lr){2-5}
        Moment & $N=10^3$ & $N=10^4$ & $N=10^5$ & $N=10^6$ & \\
        \midrule
        $\langle\xi\rangle$ & $3.507\%$ & $0.320\%$ & $0.605\%$ & $0.476\%$ & $0.151\%$  \\
        $\langle\xi^2\rangle$      & $3.011\%$  & $1.048\%$ & $0.600\%$ & $0.098\%$ & $0.068\%$ \\
        $\langle\zeta\rangle$      & $5.553\%$  & $1.132\%$ & $0.184\%$ & $0.145\%$ & $0.081\%$ \\
        $\langle\xi^3\rangle$      & $0.924\%$  & $1.230\%$ & $1.994\%$ & $1.031\%$ & $0.236\%$ \\
        $\langle\xi\zeta\rangle$   & $11.854\%$ & $4.591\%$ & $1.433\%$ & $1.119\%$ & $0.319\%$ \\
        $\langle\xi^4\rangle$      & $5.153\%$  & $0.650\%$ & $0.645\%$ & $0.207\%$ & $0.056\%$ \\
        $\langle\xi^2\zeta\rangle$ & $1.871\%$  & $2.067\%$ & $0.328\%$ & $0.273\%$ & $0.139\%$ \\
        $\langle\zeta^2\rangle$    & $12.584\%$ & $3.247\%$ & $0.409\%$ & $0.597\%$ & $0.253\%$ \\
        $\langle r^6\rangle$       & $2.564\%$  & $0.536\%$ & $0.033\%$ & $0.399\%$ & $0.119\%$ \\
        \bottomrule
    \end{tabular}
\end{table}

\begin{figure}[!htb]
    \centering
    \includegraphics[width=0.95\textwidth]
    {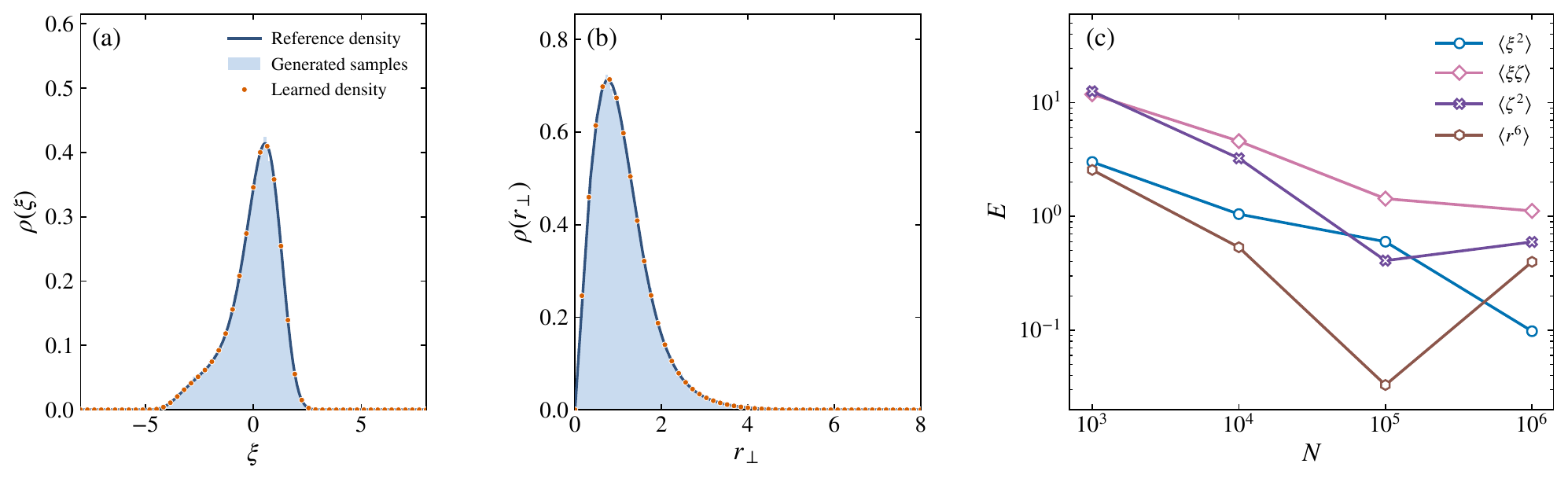}
    \caption{Sample generation and density estimation for the MaxEnt velocity distribution. (a,b) Marginal densities of the streamwise velocity $\xi$ and the transverse speed $r_\perp=\sqrt{\zeta}$: MaxEnt reference (solid lines), generated samples (histograms), and learned density (dots). (c) Relative moment errors $E$ (\%) versus the number $N$ of samples generated using four RK4 steps.}
    \label{fig:DSMC_transport_samples}
\end{figure}

{In this particular case, the quantities of interest (QoIs) are the nine velocity moments used to construct the MaxEnt distribution, i.e., $\langle \xi \rangle$, $\langle \xi^2 \rangle$, $\langle \zeta \rangle$, $\langle \xi^3 \rangle$, $\langle \xi\zeta \rangle$, $\langle \xi^4 \rangle$, $\langle \xi^2\zeta \rangle$, $\langle \zeta^2 \rangle$, and $\langle r^6 \rangle$. After training the PINNs, we evaluate the QoIs using different numbers of generated samples as well as through direct integration of the learned density. The corresponding errors with respect to the reference values are summarized in Table~\ref{tab:m9_transport_moment_errors}. We observe that: (1) the errors in the QoIs evaluated from the learned density are below $0.32\%$, indicating that the learned density accurately recovers the velocity moments; and (2) the errors in the QoIs estimated from the generated samples generally decrease with increasing sample size and tend to saturate for $N \geq 10^5$. This saturation suggests that the errors become dominated by the approximation and numerical integration errors of the learned probability flow rather than finite-sample statistical fluctuations. We further present representative results for sample generation and density estimation in Fig.~\ref{fig:DSMC_transport_samples}. Both the distributions of the generated samples and the estimated densities agree well with the corresponding reference distributions, further demonstrating the accuracy of the proposed approach.
}

To further assess the practical applicability of the learned sampler, we employ the generated molecular velocity samples to prescribe the inflow boundary condition for a truncated-domain DSMC simulation as shown in Fig.~\ref{fig:dsmc_schematic}. The generated samples are first transformed back to the original molecular velocity coordinates $\bm{c}$ and subsequently used to construct a one-sided flux-weighted velocity distribution for particle injection at the inflow boundary. Details of the transformation and sampling procedure are provided in~\ref{sec:appendix_dsmc}.


\begin{figure}[!t]
    \centering
    \includegraphics[width=0.95\textwidth]
    {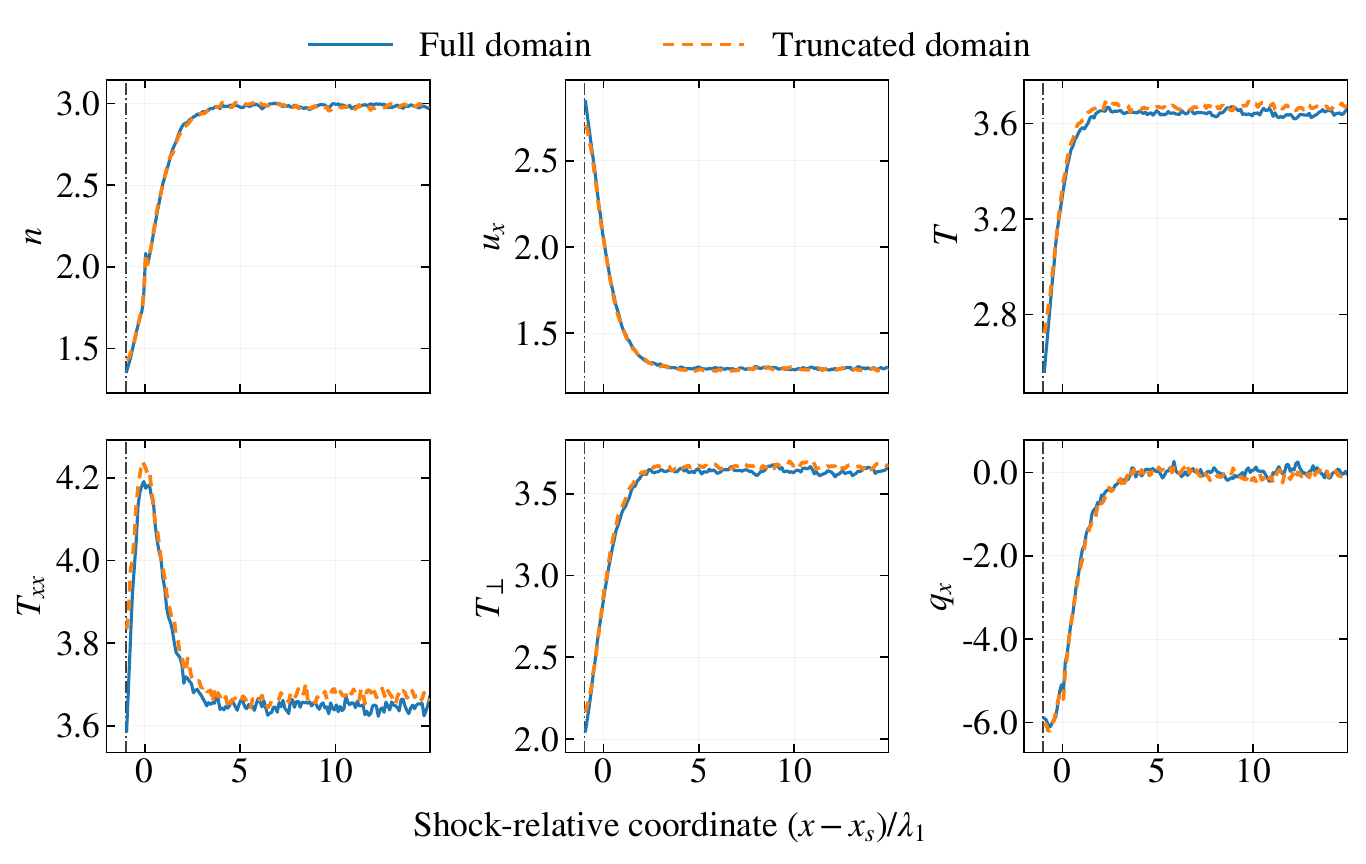}
    \caption{Comparison of macroscopic profiles obtained from the full-domain reference and truncated-domain DSMC simulations. The inflow velocities for the truncated-domain simulation are generated using the learned sampler and subjected to one-sided flux weighting. The panels show the dimensionless number density $n$, streamwise velocity $u_x$, scalar temperature $T$, directional temperatures $T_{xx}$ and $T_\perp$, and streamwise heat flux $q_x$. The vertical dash-dotted lines mark the inflow interface at $(x_\Gamma-x_s)/\lambda_1=-1$.}
    \label{fig:truncated_profiles}
\end{figure}

Fig.~\ref{fig:truncated_profiles} compares the macroscopic profiles obtained from the truncated-domain DSMC simulation with those from the full-domain reference simulation. The density, streamwise velocity, scalar and directional temperatures, and heat flux are all accurately reproduced over the retained portion of the shock layer. Together with the preceding comparisons of the marginal distributions and velocity moments, these results demonstrate the capability of the learned sampler to generate physically meaningful molecular velocity samples for prescribing inflow boundary conditions in DSMC simulations involving nonequilibrium velocity distributions.

\subsection{Sample-based generation for Gaussian mixtures}
\label{sec:sample_based}


\subsubsection{One-dimensional Gaussian mixtures}
\label{sec:exp_samp_1d}

Similarly, we test the performance of the proposed method for sample generation given empirical samples from the following three one-dimensional Gaussian mixture distributions:
\begin{align}
    \rho_{1,\mathrm{s}}^*(x)
    &= 0.5\,\mathcal{N}(x;-2,0.8^2)
    + 0.5\,\mathcal{N}(x;2,1.2^2), \nonumber\\
    \rho_{2,\mathrm{s}}^*(x)
    &= 0.4\,\mathcal{N}(x;-3,0.8^2)
    + 0.3\,\mathcal{N}(x;1,1^2)
    + 0.3\,\mathcal{N}(x;4,0.8^2), \nonumber\\
    \rho_{3,\mathrm{s}}^*(x)
    &= 0.8\,\mathcal{N}(x;-4,1.2^2)
    + 0.2\,\mathcal{N}(x;4,1^2). \nonumber
\end{align}
These targets include bimodal and trimodal distributions with different component widths and mixing weights. In contrast to the density-based setting in Sec.~\ref{sec:exp_gmm_1d}, this example investigates the ability of the proposed method to perform both sample generation and density estimation using only target samples. {For each target distribution, $10^5$ samples are used for score estimation and the construction of PINN collocation points.}

\begin{figure}[!htbp]
    \centering
    \includegraphics[width=\linewidth]
    {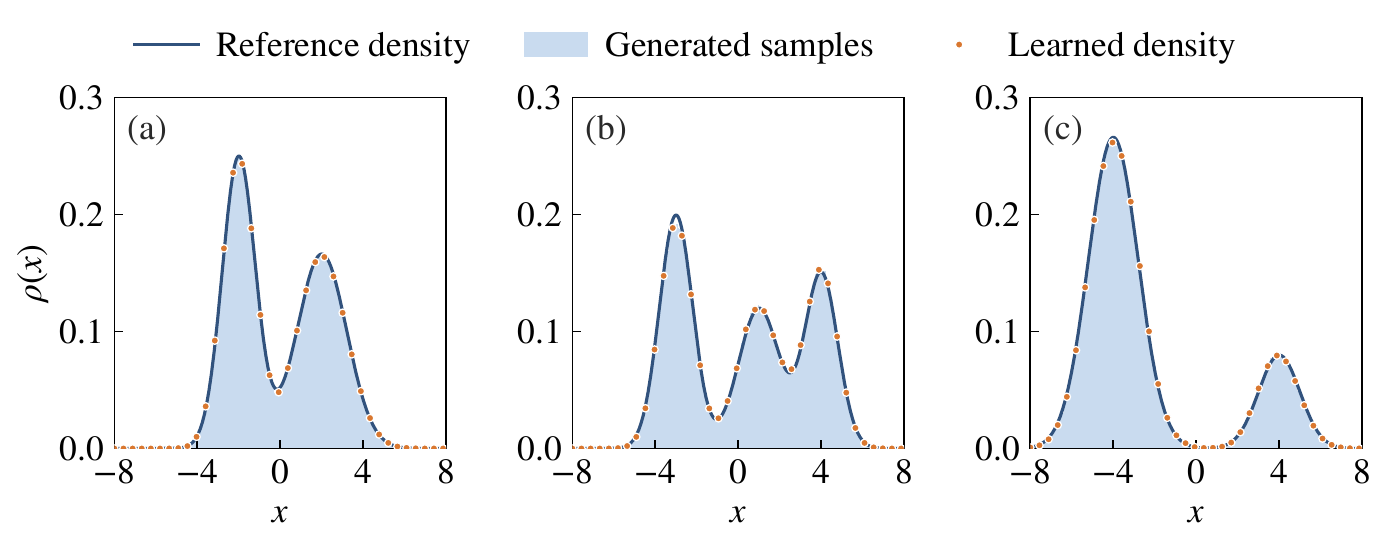}
    \caption{Sample generation and density estimation for one-dimensional Gaussian mixtures using only target samples. The light-blue histograms represent $10^5$ generated samples,  the orange markers denote the learned densities $\hat{\rho}(x,1)$, and the dark-blue solid curves represent the reference densities. Panels (a)--(c) correspond to the three target distributions $\rho_{i,\mathrm{s}}^*(x)$, $i=1,2,3$, respectively.}
    \label{fig:1d_samples}
\end{figure}

After training, we generate $10^5$ new samples using the learned velocity field. As shown in Fig.~\ref{fig:1d_samples}, the histograms of the generated samples agree well with the reference densities in all three cases. We further assess the density estimation capability of the proposed method by comparing the learned density $\exp[\hat{q}(x,1)]$ with the reference densities. The learned densities closely follow the reference curves, capturing the locations, heights, and widths of the modes, with small discrepancies around the lower-weight mode of the third mixture.

For the first two targets, comparison with Fig.~\ref{fig:1d_pdf} provides a qualitative assessment of the effect of replacing the analytical score with a sample-based estimate. Despite the additional approximation introduced by score estimation, good agreement with the reference densities is maintained in both settings. These results demonstrate that the proposed method can generate new samples and estimate the underlying probability density using only samples from the target distribution.

\subsubsection{Multidimensional Gaussian mixtures}
\label{sec:exp_samp_high}

We next assess the capability of the proposed method to recover multivariate probability densities with dependencies among variables using only samples from the target distributions. To this end, we consider two-component Gaussian mixtures in dimensions $d=2$ and $d=10$, defined as
\begin{equation}
    \rho^*(\bm{x})
    =
    \frac{1}{2}\mathcal{N}(\bm{x};-\bm{\mu}_d,\bm\Sigma_1)
    +
    \frac{1}{2}\mathcal{N}(\bm{x};\bm{\mu}_d,\bm\Sigma_2),
    \qquad \bm{x}\in\mathbb{R}^d,
\end{equation}
where $\bm{\mu}_d=2\bm{1}_d/\sqrt{d}$ and $\bm{1}_d$ denotes the $d$-dimensional vector of ones. The Euclidean distance between the two component means is fixed at $4$ in both dimensions.

We consider three structures for the component covariance matrices: (A) isotropic, (B) equicorrelated, and (C) randomly rotated anisotropic. These configurations represent target distributions with different degrees of anisotropy and cross-dimensional correlations. { For each configuration, $10^6$ empirical samples are used for score estimation and the construction of PINN collocation points.} Details of the covariance constructions and other supplementary materials for these experiments are provided in~\ref{app:multidimensional_gmm}. For each configuration, $10^6$ new samples are generated using the learned velocity field after training.
 
\begin{figure}[t]
    \centering
    \includegraphics[width=0.98\textwidth]{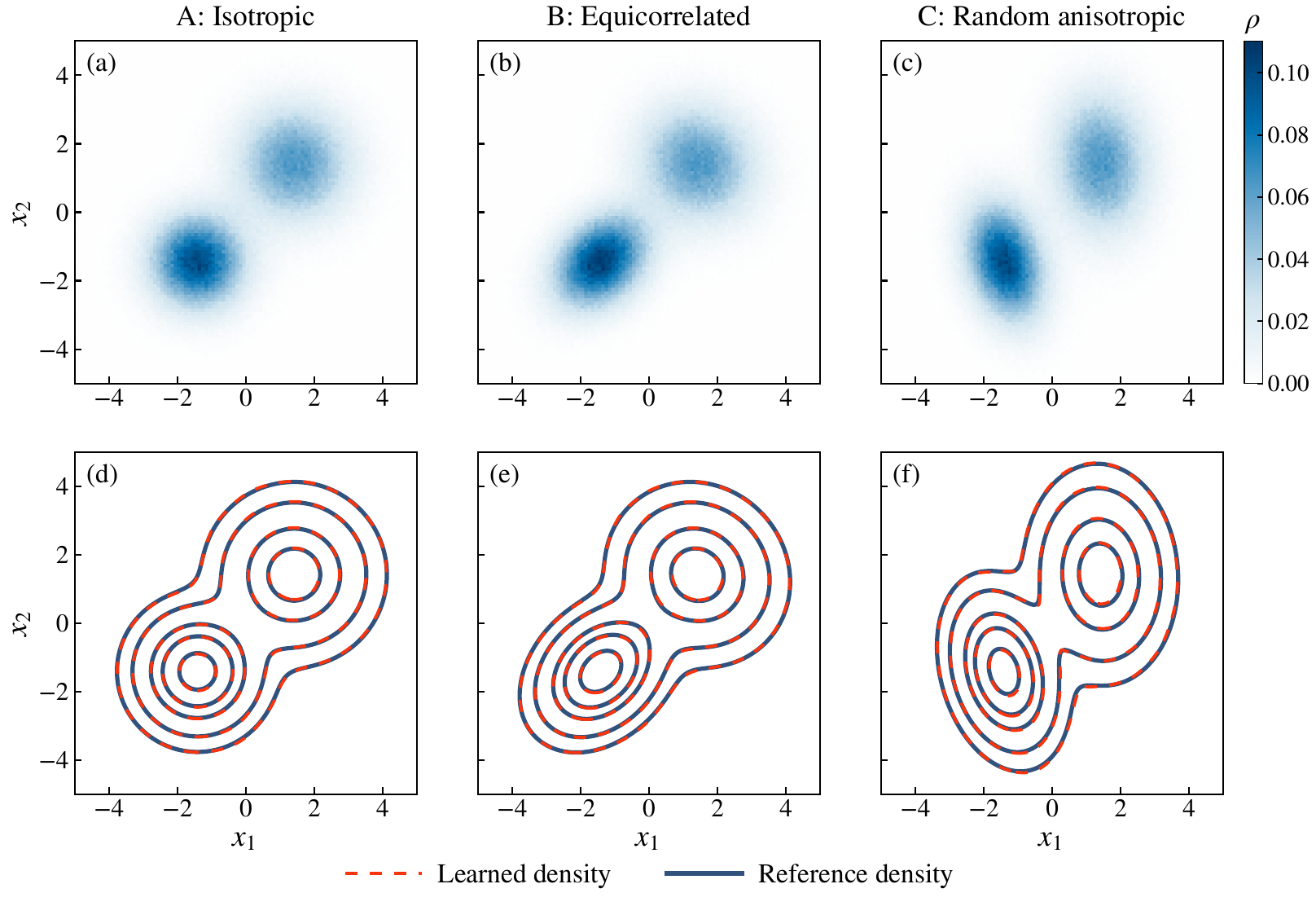}
    \caption{Sample generation and density estimation for two-dimensional Gaussian mixtures with isotropic (left), equicorrelated (middle), and randomly rotated anisotropic (right) covariance structures. The top row shows the probability density histograms of $10^6$ generated samples, while the bottom row compares the reference densities (blue solid lines) with the learned densities (red dashed lines). A common color scale is used for the histograms, and identical contour levels are used across the three configurations.}
    \label{fig:multidimensional_gmm}
\end{figure}

Fig.~\ref{fig:multidimensional_gmm} presents the generated samples and learned densities for the three two-dimensional configurations. The generated samples reproduce the bimodal structures and distinct covariance geometries of the target distributions. The learned density contours also closely follow the reference contours across all three configurations.

To quantitatively assess sample generation, we report the mean-vector error $E_\mu$, the covariance-matrix error $E_\Sigma$, and a discriminator-based estimate of the Jensen--Shannon (JS) divergence \cite{chen2021solving}. For density estimation, we report the density error $E_\rho$
and the integrated density mass $M_\rho$ defined in Eq.~\eqref{eq:density_mass}. Both quantities are evaluated over $\mathbb{R}^d$
using importance sampling.

\begin{table}[t]
    \centering
    \caption{Sample generation and density estimation results for Gaussian mixtures with isotropic (A), equicorrelated (B), and randomly rotated anisotropic (C) component covariance structures. Here, $E_\mu$, $E_\Sigma$, and $E_\rho$ denote the mean-vector, covariance-matrix, and density errors, respectively. $\widehat{\mathrm{JS}}$ denotes the estimated JS divergence and $M_\rho$ the integrated density mass.}
    \label{tab:high_dim_results}
    \small
    \setlength{\tabcolsep}{5pt}
    \renewcommand{\arraystretch}{1.15}
    \begin{tabular}{ccccccc}
        \toprule
        & & \multicolumn{3}{c}{Generated samples}
        & \multicolumn{2}{c}{Learned density} \\
        \cmidrule(lr){3-5}
        \cmidrule(lr){6-7}
        $d$ & Setting
        & $E_\mu$
        & $E_\Sigma$
        & $\widehat{\mathrm{JS}}$
        & $E_\rho$
        & $M_\rho$ \\
        \midrule
        \multirow{3}{*}{2}
        & A & 1.412\% & 1.053\%
        & $4.177\times10^{-5}$ & 1.677\% & 1.000673 \\
        & B & 1.797\% & 0.674\%
        & $3.387\times10^{-5}$ & 1.576\% & 1.000263 \\
        & C & 2.174\% & 1.830\%
        & $9.661\times10^{-5}$ & 2.398\% & 1.000425 \\
        \midrule
        \multirow{3}{*}{10}
        & A & 2.777\% & 1.442\%
        & $1.353\times10^{-6}$ & 3.036\% & 1.001628 \\
        & B & 6.773\% & 1.763\%
        & $2.623\times10^{-4}$ & 4.815\% & 1.000585 \\
        & C & 2.706\% & 1.160\%
        & $-3.011\times10^{-5}$ & 2.907\% & 1.002681 \\
        \bottomrule
    \end{tabular}
\end{table}

Table~\ref{tab:high_dim_results} summarizes the quantitative results for all six configurations. For sample generation, the mean-vector errors and covariance errors remain below $7\%$ and $1.9\%$, respectively, indicating good agreement with the first- and second-order statistics of the target distributions. The magnitudes of the discriminator-based JS estimates are below $3\times10^{-4}$ across all configurations, providing supplementary evidence of distributional agreement. The small negative estimate in setting C for $d=10$ reflects the limitations of discriminator-based estimation.

For density estimation, the relative $L_2$ errors of the reconstructed joint densities remain below $2.4\%$ in two dimensions and $4.9\%$ in ten dimensions.  The integrated masses of the learned densities deviate from unity by less than $0.27\%$ across all six configurations. 

\subsection{Bayesian inference with high-dimensional latent variables}
\label{sec:bayesian}

Bayesian neural networks (BNNs) have been widely employed for uncertainty quantification in deep learning. However, specifying appropriate functional priors through distributions over network parameters remains challenging \cite{meng2022learning}. Recent advances in deep generative modeling provide an alternative approach to learning expressive functional priors from historical realizations \cite{meng2022learning}. In this example, we investigate the applicability of the proposed framework to Bayesian posterior sampling in the high-dimensional latent space of a learned functional prior. Following~\cite{meng2022learning,zhou2025scalable}, we consider a generative prior model trained to approximate a zero-mean Gaussian process with the squared-exponential covariance kernel
\begin{equation}
    k(x,x')=\exp\left(-\frac{(x-x')^2}{2\ell^2}\right),
    \qquad x,x'\in[-1,1],
\end{equation}
where the correlation length is set to $\ell=0.1$. Each realization of the learned functional prior is represented as
\begin{equation}
    u_{\mathrm{sur}}(x,\bm{\xi})
    =
    \frac{1}{\sqrt{N_{\mathrm{basis}}}}
    \sum_{k=1}^{N_{\mathrm{basis}}}
    G_k(\bm{\xi})\phi_k(x),
\end{equation} 
where $\bm{\xi}\sim\mathcal{N}(\bm{0},\bm{I}_{d})$ is the latent variable, $N_{\mathrm{basis}}$ denotes the number of spatial basis functions and is set to 128, $G_k(\bm{\xi})$ denotes the coefficient of the $k$-th basis function, and $\phi_k(x)$ is the corresponding spatial basis function. Both $G_k$ and $\phi_k$ are neural networks trained based on the realizations from the prescribed functional prior.  Given $n$ noisy observations $\{(x_i^{\mathrm{obs}},u_i^{\mathrm{obs}})\}_{i=1}^{n}$ with independent Gaussian noise of standard deviation $\sigma_{\mathrm{noise}}$, the objective is to estimate the posterior distribution of the latent variable using Bayes' rule:
\begin{equation}
\label{eq:log_posterior}
    \rho(\bm{\xi}\mid\bm{u}^{\mathrm{obs}})
    \propto
    P(\bm{u}^{\mathrm{obs}}\mid\bm{\xi})P(\bm{\xi}),
\end{equation}
where $P(\bm{u}^{\mathrm{obs}}\mid\bm{\xi})$ and $P(\bm{\xi})$ denote the likelihood and the standard Gaussian prior density, respectively.

In this example, we set $d=32$, resulting in a 32-dimensional posterior sampling problem. Two observation configurations are considered: seven equally spaced observations with $\sigma_{\mathrm{noise}}=0.2$ and ten randomly located observations with $\sigma_{\mathrm{noise}}=0.3$. Posterior samples of the latent variable are generated by integrating the learned velocity field with initial conditions drawn from the standard Gaussian distribution. The resulting samples are then mapped to the function space through the pre-trained generative model  to estimate the posterior mean and uncertainty of $u$. We emphasize that the objective of this example is to assess the capability of the proposed method for posterior sampling in a high-dimensional latent space. Although the generative model is trained to approximate a Gaussian process and both the latent prior and observation noise are Gaussian, the nonlinear mappings $G_k(\bm{\xi})$ generally lead to a non-Gaussian posterior in the latent space. The analytical posterior in function space obtained via standard Gaussian process regression does not directly provide samples from this latent posterior. We therefore employ Hamiltonian Monte Carlo (HMC)~\cite{betancourt2017conceptual} to generate reference posterior samples under the same learned functional prior.



Recent studies~\cite{hu2025score,sun2024dynamical} have demonstrated the effectiveness of trajectory-based collocation strategies in PINNs for solving high-dimensional Fokker--Planck equations and learning probability transport. The basic idea is to sample collocation points along trajectories generated by the learned velocity field, rather than uniformly over the entire computational domain. This allows the training to focus on regions that are more relevant to the evolution of the probability density, particularly in high-dimensional spaces. Inspired by these studies, we adopt a trajectory-informed mixed collocation strategy that incorporates intermediate trajectory points for PDE residual evaluation and trajectory endpoints for terminal score matching. For comparison, we also consider uniform collocation over $[-2,2]^{32}$ while keeping the network architectures and loss functions unchanged. Further implementation details are provided in~\ref{app:bayesian}.

\begin{figure}[!htb]
    \centering
    \includegraphics[width=\linewidth]{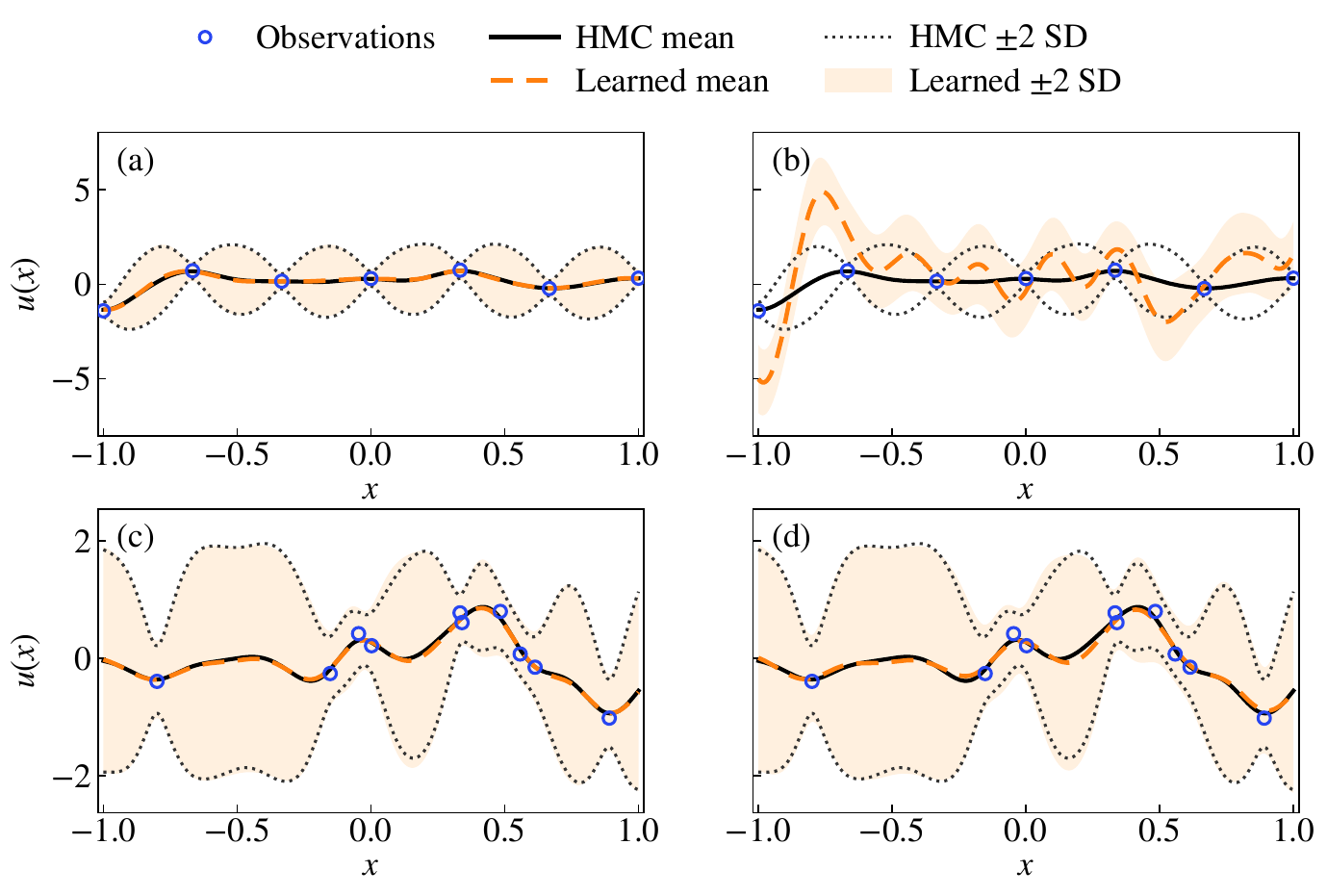}
    \caption{Comparison of posterior predictive distributions obtained using trajectory-informed mixed and uniform collocation against HMC references. The top and bottom rows correspond to seven equally spaced observations with  $\sigma_{\mathrm{noise}}=0.2$ and ten randomly located observations with $\sigma_{\mathrm{noise}}=0.3$, respectively. The left and right columns correspond to mixed and uniform collocation, respectively. Black solid curves and orange dashed curves represent the posterior predictive means obtained by HMC and the learned probability flow, respectively. Dark gray dotted curves and light orange shaded regions indicate the corresponding mean $\pm$ two pointwise standard deviations. Open blue circles indicate noisy observations.}
    \label{fig:bayesian}
\end{figure}

Fig.~\ref{fig:bayesian} compares the posterior predictive means and uncertainty bands (mean $\pm$ two pointwise standard deviations) obtained using mixed and uniform collocation with the HMC reference results, while Table~\ref{tab:bayesian_errors} reports the corresponding mean ($E_\mu$) and standard deviation ($E_\sigma$) errors. Posterior predictive statistics are computed using $10^6$ samples from each sampling method. The results obtained using mixed collocation agree well with the HMC references in both observation settings. For seven equally spaced observations, $E_\mu$ and $E_\sigma$ are $8.053\%$ and $2.962\%$, respectively. Both errors are below $6\%$ for ten randomly located observations. In contrast, uniform collocation yields larger errors, particularly in the seven-observation case, where $E_\mu$ and $E_\sigma$ reach $375.724\%$ and $49.380\%$, respectively. These results demonstrate the effectiveness of the proposed framework for high-dimensional Bayesian posterior sampling when appropriate collocation strategies are employed.


\begin{table}[!htb]
    \centering
    \caption{Posterior predictive errors obtained using trajectory-informed mixed and uniform collocation for different numbers of generated samples. Here, $E_\mu$ and $E_\sigma$ denote the errors in the posterior predictive mean and pointwise standard deviation, respectively. Observations are equally spaced for $n=7$ and randomly located for $n=10$. The reference statistics are estimated from $10^6$ HMC samples.}
    \label{tab:bayesian_errors}
    \begin{tabular}{lcccccc}
        \toprule
        & & \multicolumn{4}{c}{Mixed} & Uniform \\
        \cmidrule(lr){3-6}
        \cmidrule(lr){7-7}
        Configuration & Error
        & $N=10^3$ & $N=10^4$ & $N=10^5$
        & $N=10^6$ & $N=10^6$ \\
        \midrule
        $n=7$, $\sigma_{\mathrm{noise}}=0.2$
        & $E_\mu$
        & 13.483\% & 8.310\% & 8.053\% & 8.053\% & 375.724\% \\
        & $E_\sigma$
        & 3.568\% & 2.915\% & 2.959\% & 2.962\% & 49.380\% \\
        \midrule
        $n=10$, $\sigma_{\mathrm{noise}}=0.3$
        & $E_\mu$
        & 7.098\% & 6.173\% & 5.717\% & 5.720\% & 11.881\% \\
        & $E_\sigma$
        & 4.956\% & 5.948\% & 5.749\% & 5.738\% & 8.287\% \\
        \bottomrule
    \end{tabular}
\end{table}

Table~\ref{tab:bayesian_errors} also illustrates the effect of sample size on posterior predictive accuracy under mixed collocation. Increasing the sample size from $10^5$ to $10^6$ leads to negligible changes in both $E_\mu$ and $E_\sigma$. This suggests that finite-sample statistical fluctuations are no longer the dominant source of error.


\subsection{Amortized sampling and density estimation}
\label{sec:pre-trained}

To investigate the capability of the proposed method for amortized sampling and density estimation, { we consider a parameterized Boltzmann family $\rho^*(\bm{x};\bm{\eta})\propto \exp[-H(\bm{x};\bm{\eta})]$ based on the potential introduced in \cite{noe2019boltzmann},} where $\bm{\eta}=(a_1,a_2,a_3,a_4)$ and
\begin{equation}
    \label{eq:parametric_boltzmann}
    H(x_1,x_2;\bm{\eta})
    =
    \frac{a_1}{4}x_1^4
    -
    \frac{a_2}{2}x_1^2
    +
    a_3x_1
    +
    \frac{a_4}{2}x_2^2,
\end{equation}
with $a_1\in[1.5,3]$, $a_2\in[1,4]$, $a_3\in[0.5,1]$, and $a_4\in[1,3]$. As the parameters vary, the potential along $x_1$ changes between single-well and asymmetric double-well configurations, while the $x_2$ marginal remains Gaussian with variance $1/a_4$. This particular case therefore provides target distributions with varying modal structures, relative modal probabilities, and spatial spreads.

The distribution parameters $\bm{\eta}$ are supplied as additional inputs to both the log-density and velocity networks. During training, the four parameters are independently sampled from uniform distributions over their respective ranges, together with the spatiotemporal collocation points. The spatial training domain is $\Omega_{\mathrm{train}}=[-3,3]\times[-5,5]$. The network architectures and optimization settings are provided in~\ref{app:pinn_implementation}.

\begin{figure}[!htb]
    \centering
    \includegraphics[width=\textwidth]{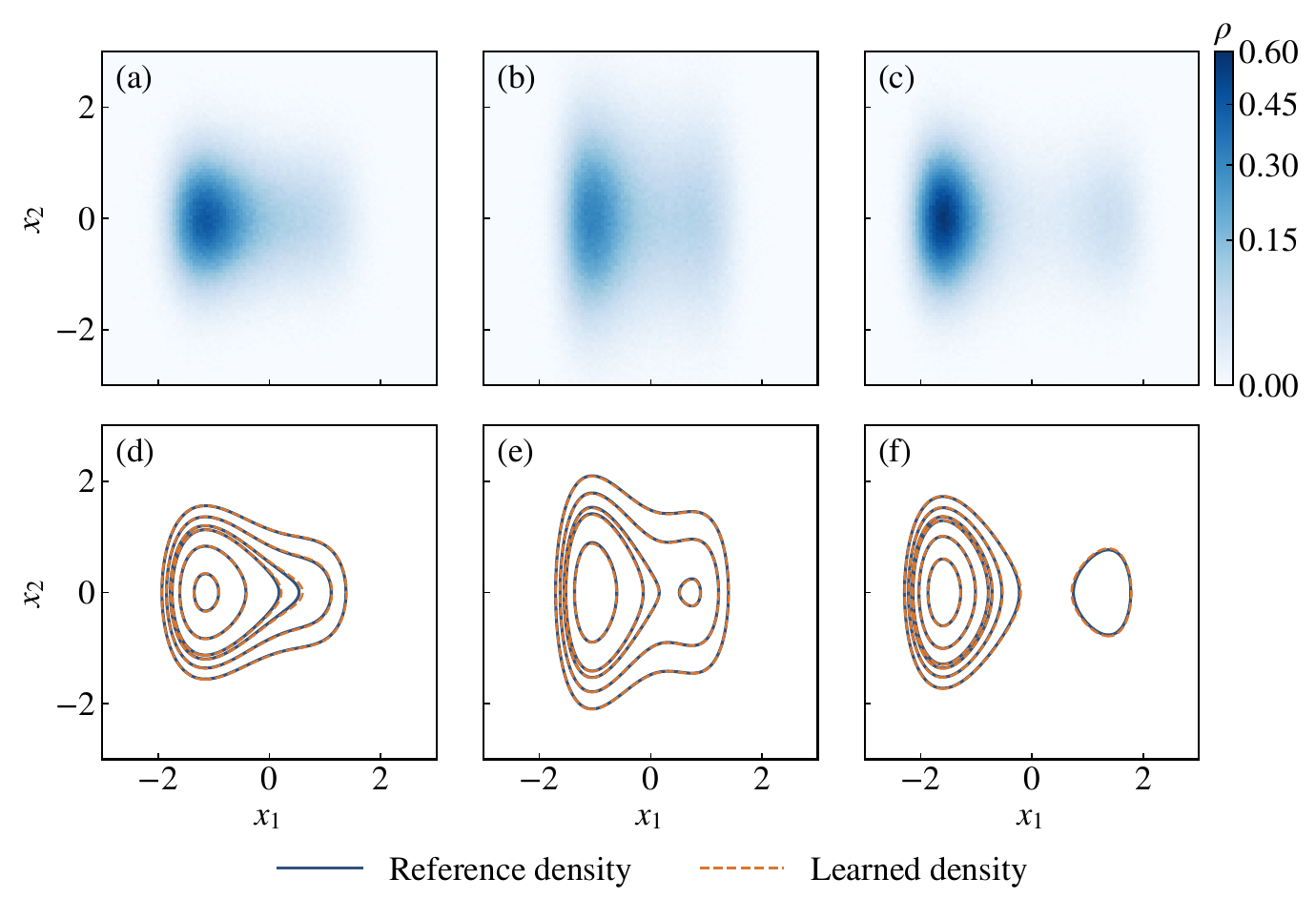}
    \caption{Sample generation and density estimation for three representative configurations of the four-parameter Boltzmann family. From left to right, the parameter configurations $(a_1,a_2,a_3,a_4)$ are $(1.825,1.549,0.996,2.398)$, $(2.927,2.569,0.714,1.160)$, and $(1.684,3.787,0.847,2.127)$, respectively. The top row shows the density histograms of $10^6$ generated samples, while the bottom row compares the reference densities (blue solid lines) with the learned densities (orange dashed lines). A common color scale is used for the histograms, and identical contour levels are used across all three configurations.}
    \label{fig:pre-trained_qualitative}
\end{figure}

After training, the model is evaluated at twenty independently drawn parameter configurations within the prescribed ranges, without further optimization. For each configuration, we generate $10^6$ samples by integrating the learned velocity field and directly evaluate the corresponding density as $\hat{\rho}(\bm{x},1;\bm{\eta})=\exp[\hat{q}(\bm{x},1;\bm{\eta})]$. Fig.~\ref{fig:pre-trained_qualitative} illustrates the results for three representative configurations with distinct modal structures and spatial spreads. The generated samples capture the overall distributional features of the targets, while the learned density contours closely follow the reference contours, with some discrepancies around the lower-density mode in the rightmost configuration.

To quantitatively assess sample generation, we compute the componentwise errors in the mean vector and covariance matrix. Owing to the separability of the potential, the reference moments are obtained by one-dimensional numerical quadrature for the $x_1$ marginal and analytical expressions for the Gaussian $x_2$ marginal. For density estimation, we compute the relative $L_2$ error
$E_\rho$ and the integrated density mass error $E_M=|M_\rho-1|$. The density integrals are evaluated over $\Omega_{\mathrm{eval}}=[-5,5]\times[-8,8]$ on a $1001\times1601$ grid.  

\begin{table}[htbp]
    \centering
    \caption{Sample generation and density estimation errors for the Boltzmann family. For each error metric, the average and maximum values are computed across twenty test parameter configurations. Sample statistics are computed from $10^6$ generated samples per configuration.}
    \small
    \begin{tabular}{lccc}
        \toprule
        Evaluation & Error & Average & Maximum \\
        \midrule
        \multirow{5}{*}{Generated samples}
        & $E_{\mu_1}$       & $0.795\%$ & $2.962\%$ \\
        & $E_{\mu_2}$       & $0.139\%$ & $0.385\%$ \\
        \cmidrule(lr){2-4}
        & $E_{\Sigma_{11}}$ & $0.943\%$ & $3.958\%$ \\
        & $E_{\Sigma_{22}}$ & $0.587\%$ & $1.501\%$ \\
        & $E_{\Sigma_{12}}$ & $0.081\%$ & $0.242\%$ \\
        \midrule
        \multirow{2}{*}{Learned density}
        & $E_\rho$          & $0.829\%$ & $2.102\%$ \\
        & $E_M$             & $0.641\%$ & $2.236\%$ \\
        \bottomrule
    \end{tabular}
    \label{tab:pre-trained_global}
\end{table}

As shown in Table~\ref{tab:pre-trained_global}, across the twenty test parameter configurations, the average componentwise errors in the mean vector and covariance matrix are below $1\%$, with maximum errors below $4\%$. The small errors in $\mu_2$ and $\Sigma_{12}$ indicate that the generated samples accurately recover the zero mean of $X_2$ and the vanishing cross-covariance of the target distributions. For density estimation, the average and maximum values of $E_\rho$ are $0.829\%$ and $2.102\%$, respectively. The integrated masses of the learned densities remain close to unity, with an average deviation of $0.641\%$ and a maximum deviation of $2.236\%$.

To further assess the efficiency of amortized sampling, we compare sample generation through the learned probability flow with HMC using the same twenty test parameter configurations. For the learned probability flow, we consider the explicit Euler method with $50$ steps and the fourth-order Runge--Kutta (RK4) method with $4$ and $10$ steps. For HMC, we consider both a single chain and $100$ parallel chains, with a step size of $0.1$, $10$ leapfrog steps per transition, and $1{,}000$ burn-in transitions per chain. For each sample size $N\in\{10^3,10^4,10^5\}$, we perform twenty independent repetitions for each parameter configuration. All methods are implemented in JAX and evaluated on NVIDIA GeForce RTX 3090 GPUs.

\begin{figure}[!htb]
    \centering
    \includegraphics[width=\textwidth]{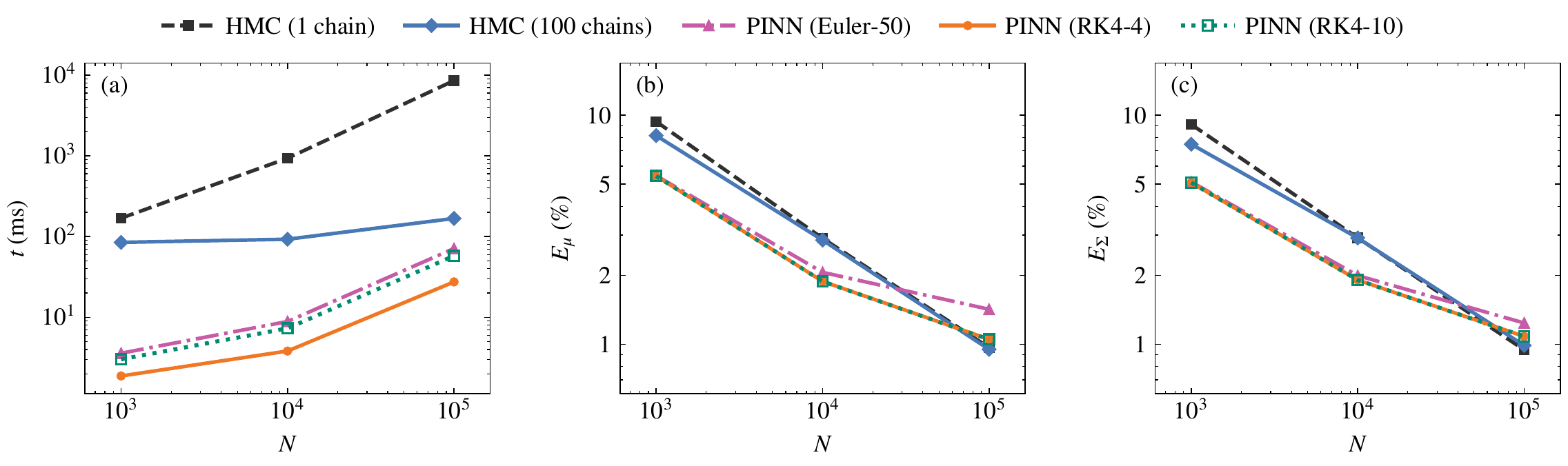}
    \caption{Comparison of sampling efficiency and accuracy between HMC and the pre-trained probability flow for the four-parameter Boltzmann family. Here, $N$ denotes the number of generated samples. HMC is evaluated using one and 100 parallel chains, while the learned probability flow is integrated using 50 Euler steps or four and ten RK4 steps. (a) Total generation time. (b) Relative mean-vector error $E_\mu$. (c) Relative covariance-matrix error $E_\Sigma$. Results are averaged over twenty parameter configurations with twenty independent repetitions per configuration. The generation time includes initialization, HMC burn-in, sampling, and data transfer, but excludes offline training and JIT compilation.}
    \label{fig:pre-trained_efficiency}
\end{figure}

As shown in Fig.~\ref{fig:pre-trained_efficiency}(a), parallelizing HMC substantially reduces the generation time compared with its single-chain implementation. Nevertheless, the pre-trained probability flow achieves shorter generation times than both HMC implementations across all tested sample sizes. In particular, RK4 with four steps achieves speedups of approximately $45.2\times$, $24.3\times$, and $6.1\times$ over HMC with $100$ parallel chains for $N=10^3$, $10^4$, and $10^5$, respectively. The pronounced acceleration at smaller sample sizes is partly attributed to the absence of burn-in in the learned sampler.

As shown in Fig.~\ref{fig:pre-trained_efficiency}(b,c), the moment errors decrease with increasing sample size for all methods. The learned probability flow achieves smaller average moment errors than HMC at $N=10^3$ and $10^4$, whereas HMC achieves slightly smaller errors at $N=10^5$. Increasing the number of RK4 steps from four to ten provides only marginal improvements in accuracy, suggesting that further reducing the numerical integration error may have a limited effect on the overall sampling accuracy. These results indicate that a small number of integration steps can provide a favorable balance between sampling accuracy and computational efficiency.

Overall, these results demonstrate that a single pre-trained model can provide accurate sample generation and direct density estimation across a family of target distributions without parameter-specific retraining. Moreover, the learned probability flow enables efficient online sampling with only a few numerical integration steps, providing a practical approach to amortized sampling when repeated access to parameter-dependent distributions is required.

\section{Summary}
\label{sec:conclusion}

In this work, we have developed a unified framework for generative sampling and probability density estimation in two practically important scenarios: (1) the target probability density is known up to a normalization constant, and (2) only empirical samples from the target distribution are available. By viewing the transformation of probability distributions as a transport process, we formulate both scenarios as an inverse problem governed by the continuity equation, with the score of the target distribution serving as the terminal condition. The terminal score formulation eliminates the need to explicitly estimate the normalization constant in the first scenario or reconstruct the target density beforehand in the second. Physics-informed neural networks are employed to jointly learn the transport velocity field and the evolving log-density. Once trained, the resulting model provides two complementary representations of the target distribution: a reusable generative sampler and an explicit approximation of the normalized probability density. In particular, the learned density can be directly evaluated without numerical integration along probability flow trajectories, as is typically required in continuous normalizing flows. Furthermore, the invariance of the terminal score to the normalization constant naturally facilitates the extension of the proposed framework to amortized sampling and density estimation without separately learning the parameter-dependent normalization constants.

We have systematically investigated the performance of the proposed framework using a series of benchmark distributions and representative scientific computing problems. The numerical results demonstrate its capability to generate samples and reconstruct probability densities with multimodal structures and cross-dimensional dependencies in both scenarios. In particular, comparisons with three normalizing flow models demonstrate the effectiveness of the proposed method in recovering the low-probability mode of a strongly asymmetric bimodal Boltzmann distribution. The applicability of the proposed framework to scientific computing is further demonstrated through nonequilibrium molecular velocity generation for DSMC simulations, where macroscopic moments can also be accurately evaluated through direct integration of the learned density, and Bayesian posterior sampling in a 32-dimensional latent space. Finally, numerical experiments on a four-parameter family of Boltzmann distributions demonstrate that a single pre-trained model can accurately perform both generative sampling and density estimation for unseen parameter configurations without further training.

Several challenges remain to be addressed in future work. First, the accuracy of sample generation and density estimation in the sample-based scenario depends on the quality of the estimated score, particularly for high-dimensional distributions and distributions with well-separated modes. Second, the selection of collocation points and the optimization of PINNs play important roles in accurately learning probability flows, especially for high-dimensional and sharply concentrated target distributions. Adaptive collocation strategies and advanced training algorithms for high-dimensional PDEs may help address these challenges. Third, further investigations are needed to improve the computational efficiency of model training and sample generation, as well as to quantify the consistency between the generated samples and the directly estimated probability density.

Beyond generative sampling, the explicit density representation provided by the present framework opens up opportunities for developing alternative computational strategies in scientific computing. For instance, in particle-based kinetic simulations, macroscopic quantities can potentially be evaluated through numerical integration of the learned velocity distribution function rather than exclusively relying on finite-particle estimators, thereby reducing statistical fluctuations associated with particle sampling. Combined with the capability for amortized sampling and density estimation, the proposed framework may provide a reusable computational tool for scientific applications involving repeated sampling and statistical computations across varying physical conditions.

\section*{Acknowledgements}
S. C., F. F., and X. M. acknowledge the support of the Interdisciplinary Research Program of HUST (No. 2024JCYJ003). T. X. and X. M. also acknowledge the support of the State Key Laboratory of High Temperature Gas Dynamics (No. 2025LHDKF23).

\appendix

\section{Supplementary methodology and general implementation details}
\label{sec:appendix_details}

\subsection{Non-uniqueness of the velocity field and velocity-norm regularization}
\label{app:velocity_nonuniqueness}

\begin{figure}[!htb]
    \centering
    \includegraphics[width=0.9\textwidth]{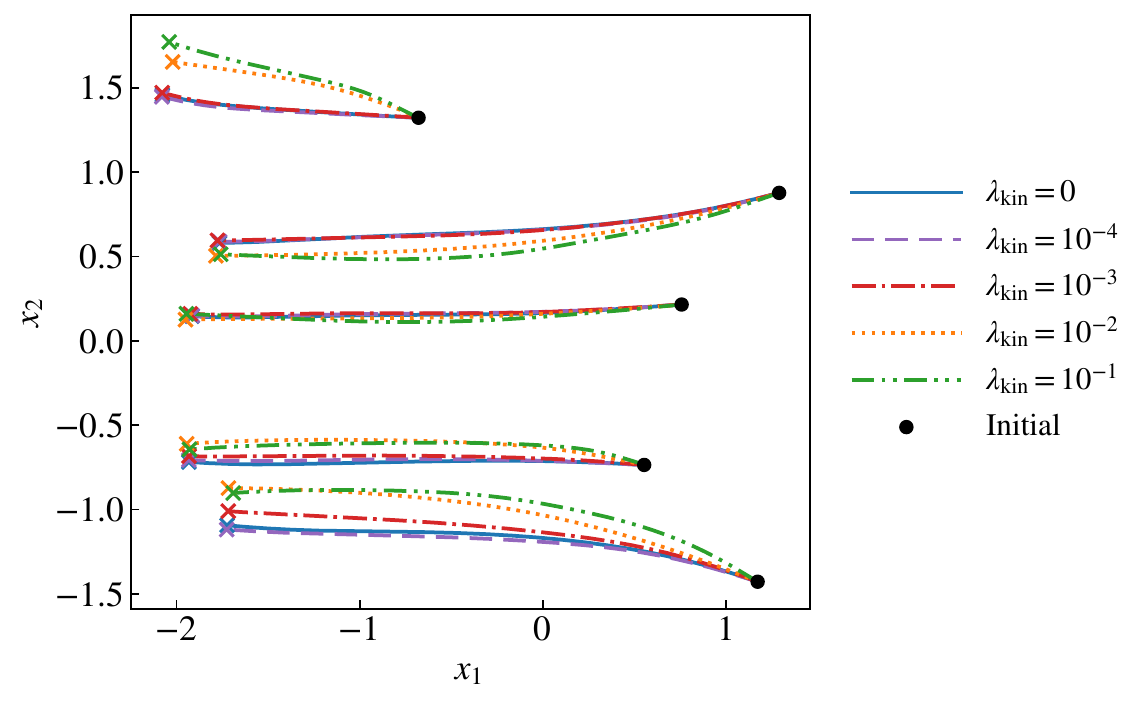}
    \caption{Transport trajectories for the two-dimensional Boltzmann distribution under different velocity-norm regularization weights $\lambda_{\mathrm{kin}}$. For each weight, trajectories are generated from the same five initial positions (black dots), with their terminal positions marked by crosses of the corresponding colors.}
    \label{fig:lambda_kin}
\end{figure}

We examine the effect of velocity-norm regularization in Eq.~\eqref{eq:regularized_loss} using the two-dimensional Boltzmann distribution in Sec.~\ref{sec:exp_boltz}. Keeping the network architectures and training configurations unchanged, we consider five regularization weights:
\begin{equation}
    \lambda_{\mathrm{kin}}
    \in
    \left\{0,10^{-4},10^{-3},10^{-2},10^{-1}\right\}.
\end{equation}
Fig.~\ref{fig:lambda_kin} compares five representative transport trajectories originating from the same initial conditions for each regularization weight. It is observed that the trajectories for $\lambda_{\rm{kin}} \le 10^{-3}$ remain qualitatively similar, with slight discrepancies from those obtained with $\lambda_{\rm{kin}}=10^{-2}$ and $10^{-1}$.



To further assess the effect of regularization, we evaluate six quantities: the field-averaged kinetic energy, trajectory-based kinetic energy, mean path length, mean trajectory straightness, and relative errors in the sample mean vector and covariance matrix. The field-averaged kinetic energy is computed by averaging $\frac{1}{2}\|\bm{v}(\bm{x},t)\|_2^2$ over $10^5$ uniformly sampled spatiotemporal points in $\Omega\times[0,1]$, where $\Omega=[-3,3]\times[-8,8]$. The trajectory-based kinetic energy~\cite{benamou2000computational} is computed by integrating $\frac{1}{2}\|\bm{v}(\bm{X}_t,t)\|_2^2$ along each trajectory over $t\in[0,1]$ and averaging over all trajectories. The path length is calculated as the sum of Euclidean distances between consecutive points along each trajectory, while trajectory straightness is defined as the ratio of the endpoint displacement to the path length~\cite{benhamou2004reliably}. Both quantities are averaged over all trajectories, excluding zero-length trajectories when evaluating straightness. All trajectory-based quantities are evaluated using $10^3$ trajectories initialized from the standard Gaussian distribution and computed using the RK4 method with $1{,}000$ time steps to ensure sufficient temporal resolution.

\begin{table}[!htbp]
\centering
\small
\setlength{\tabcolsep}{4pt}
\caption{Effects of velocity-norm regularization on probability transport for the two-dimensional Boltzmann distribution. Here, $\lambda_{\mathrm{kin}}$ denotes the regularization weight. Field energy and Traj. energy denote the field-averaged and trajectory-based kinetic energies, respectively. Path length and Straightness denote the mean trajectory length and mean trajectory straightness, respectively. $E_\mu$ and $E_\Sigma$ denote the mean-vector and covariance-matrix errors, respectively, evaluated using $10^6$ generated samples.}
\label{tab:kinetic_ablation}
\begin{tabular}{ccccccc}

\toprule
$\lambda_{\mathrm{kin}}$ & Field energy & Traj. energy & Path length & Straightness &   $E_\mu$ & $E_\Sigma$  \\
\midrule
$0$       & 1.766 & 2.602 & 1.980 & 0.987 & 0.040\% & 0.203\% \\
$10^{-4}$ & 1.714 & 2.579 & 1.979 & 0.988 & 0.063\% & 0.239\% \\
$10^{-3}$ & 1.435 & 2.468 & 1.983 & 0.987 & 0.087\% & 0.594\% \\
$10^{-2}$ & 0.879 & 2.319 & 1.995 & 0.989 & 0.539\% & 3.656\% \\
$10^{-1}$ & 0.476 & 2.690 & 1.953 & 0.987 & 3.386\% & 23.856\% \\
\bottomrule
\end{tabular}
\end{table}

As shown in Table~\ref{tab:kinetic_ablation}, increasing $\lambda_{\mathrm{kin}}$ monotonically reduces the field-averaged kinetic energy but does not consistently reduce the trajectory-based kinetic energy. Moreover, the trajectory geometry remains largely unchanged, while the errors in the sample mean and covariance increase monotonically. Given the limited effect on trajectory geometry and the deterioration in sampling accuracy, we set $\lambda_{\mathrm{kin}}=0$ in the main numerical experiments. We note that this observation is specific to the unweighted velocity-norm penalty considered here.

\subsection{Implementation details on PINNs}
\label{app:pinn_implementation}


The log-density and velocity fields are parameterized by two fully connected neural networks with identical hidden-layer architectures. The loss-balancing coefficient in Eq.~\eqref{eq:pinn_loss}
is set to $\lambda=1/d$, where $d$ is the dimension of the sampling space. Both networks are trained using Adam~\cite{kingma2014adam} with cosine learning-rate annealing~\cite{loshchilov2016sgdr} and $1{,}000$ collocation points for each loss term at every optimization step. The network architectures and training configurations are summarized in Table~\ref{tab:hyperparams_pinns}.

\begin{table}[H]
\centering
\caption{PINN architectures and training configurations. Width and depth denote the number of neurons per hidden layer and the number of hidden layers, respectively.}
\label{tab:hyperparams_pinns}
\small
\begin{tabular}{cccc}
\toprule
Experiment & Width $\times$ Depth & Iterations & Learning rate \\
\midrule
Sec.~\ref{sec:exp_gmm_1d}   & $50 \times 3$   & $80{,}000$  & $10^{-3} \to 10^{-5}$ \\
Sec.~\ref{sec:exp_boltz}                    & $100 \times 5$  & $100{,}000$ & $10^{-3} \to 10^{-5}$ \\
Sec.~\ref{sec:dsmc_maxent_transport}        & $100 \times 5$  & $200{,}000$ & $10^{-3} \to 10^{-6}$ \\
\midrule
Sec.~\ref{sec:exp_samp_1d}    & $50 \times 3$  & $80{,}000$  & $10^{-3} \to 10^{-5}$ \\
Sec.~\ref{sec:exp_samp_high}                & $100 \times 5$  & $100{,}000$ & $10^{-3} \to 10^{-5}$ \\
\midrule
Sec.~\ref{sec:bayesian}                     & $100 \times 5$  & $200{,}000$ & $10^{-4} \to 10^{-6}$ \\
\midrule
Sec.~\ref{sec:pre-trained}                   & $100 \times 5$  & $200{,}000$ & $10^{-3} \to 10^{-5}$ \\
\bottomrule
\end{tabular}
\end{table}

For the density-based experiments in Sec.~\ref{sec:density_based} and the uniform-collocation baseline in Sec.~\ref{sec:bayesian}, spatial coordinates are sampled uniformly over the prescribed training domain $\Omega$, with independent temporal coordinates drawn from $\mathcal{U}(0,1)$. Terminal score collocation points are sampled uniformly over $\Omega$ at $t=1$. For the parameterized Boltzmann family in Sec.~\ref{sec:pre-trained}, the distribution parameters are sampled independently of the spatiotemporal collocation points.

\section{Details for density-based generation cases}
\subsection{Normalizing flow baselines}
\label{app:nf_details}


The three normalizing flow models (RealNVP~\cite{dinh2017density}, IAF~\cite{kingma2016improved}, and NSF~\cite{durkan2019neural}) employed in Sec.~\ref{sec:exp_boltz} consist of 16 transformation layers with alternating coordinate orderings. Each conditioning network comprises two hidden layers with 64 neurons per layer and $\tanh$ activation functions. For NSF, rational-quadratic splines with 16 bins are defined over $[-5,5]$, with identity transformations outside this interval. All three models are trained using the Adam optimizer~\cite{kingma2014adam} for $50{,}000$ iterations with a batch size of $1{,}000$ and a cosine-annealed learning rate~\cite{loshchilov2016sgdr} decreasing from $10^{-3}$ to $10^{-5}$. During training, the gradient norm is clipped at 10. Neither temperature annealing nor initialization based on target samples is employed.

\subsection{DSMC normal-shock configuration and interface coupling}
\label{sec:appendix_dsmc}

For the planar normal shock considered in Sec.~\ref{sec:dsmc_maxent_transport}, argon is modeled as a monatomic ideal gas with a molecular mass of $m=6.6335\times10^{-26}\,\mathrm{kg}$ and a specific heat ratio of $\gamma=5/3$. Intermolecular collisions are described by the HS model~\cite{bird1994molecular}, for which the dynamic viscosity is proportional to the square root of the temperature.

The superscript $\mathrm{dim}$ distinguishes dimensional variables from their nondimensional counterparts, and the subscripts $1$ and $2$ denote the upstream and downstream equilibrium states, respectively. To specify a dimensional realization of the nondimensional shock problem, we choose an upstream temperature of $T_1^{\mathrm{dim}}=300\,\mathrm{K}$ and an upstream number density of $n_1^{\mathrm{dim}}=10^{22}\,\mathrm{m}^{-3}$. The effective HS diameter is set to $d_{\mathrm{HS}}=3.60\times10^{-10}\,\mathrm{m}$, such that the viscosity predicted by the HS model approximately matches the reference dilute-gas viscosity of argon at the upstream temperature~\cite{sotiriadou2025reference}.

For the HS model, the dimensional total collision cross-section is $\sigma_T^{\mathrm{dim}}=\pi d_{\mathrm{HS}}^2$. The upstream mean free path, reference thermal velocity, and characteristic time are defined as
\[
    \lambda_1^{\mathrm{dim}}
    =
    \frac{1}{
        \sqrt{2}\,n_1^{\mathrm{dim}}
        \sigma_T^{\mathrm{dim}}
    },
    \qquad
    c_0
    =
    \sqrt{\frac{k_BT_1^{\mathrm{dim}}}{m}},
    \qquad
    t_0
    =
    \frac{\lambda_1^{\mathrm{dim}}}{c_0}.
\]
Here, $k_B$ is the Boltzmann constant. These reference scales are approximately $1.737\times10^{-4}\,\mathrm{m}$, $2.499\times10^2\,\mathrm{m\,s^{-1}}$, and $6.950\times10^{-7}\,\mathrm{s}$, respectively.

The spatial coordinate, time, number density, temperature, molecular velocity, and streamwise bulk velocity are nondimensionalized as
\[
\begin{aligned}
    x &= \frac{x^{\mathrm{dim}}}{\lambda_1^{\mathrm{dim}}},
    &\qquad
    t &= \frac{t^{\mathrm{dim}}}{t_0},\\
    n &= \frac{n^{\mathrm{dim}}}{n_1^{\mathrm{dim}}},
    &
    T &= \frac{T^{\mathrm{dim}}}{T_1^{\mathrm{dim}}},\\
    \bm{c} &= \frac{\bm{c}^{\mathrm{dim}}}{c_0},
    &
    u &= \frac{u^{\mathrm{dim}}}{c_0}.
\end{aligned}
\]
The reference scales for pressure and heat flux are $n_1^{\mathrm{dim}}k_BT_1^{\mathrm{dim}}$ and $mn_1^{\mathrm{dim}}c_0^3$, respectively. Unless otherwise specified, all simulation quantities in what follows are expressed in nondimensional form.

Under this nondimensionalization, the upstream number density, temperature, and mean free path satisfy $n_1=T_1=\lambda_1=1$, and the upstream streamwise velocity is $u_1=M_1\sqrt{\gamma T_1}\approx3.873$. The Rankine--Hugoniot relations give the downstream equilibrium state $n_2=3$, $u_2\approx1.291$, and $T_2=11/3$.

The full-domain DSMC reference simulation is performed in one spatial dimension with three molecular velocity components. HS collisions are handled using the NTC procedure. The nondimensional collision kernel is given by $\sigma_T g$, where $g=\|\bm{c}_i-\bm{c}_j\|_2$ is the relative speed of a particle pair and
\[
    \sigma_T
    =n_1^{\mathrm{dim}}\lambda_1^{\mathrm{dim}}
    \sigma_T^{\mathrm{dim}}
    =\frac{1}{\sqrt{2}}.
\]

The computational domain is $[-15,15]$, with a cell size of $\Delta x=0.1$ and a time step of $\Delta t=5\times10^{-3}$. For a unit cross-sectional area, a statistical particle weight of $W=1/600$ corresponds to $60$ simulation particles per cell in the upstream equilibrium state. The left and right boundaries are maintained as Maxwellian reservoirs corresponding to the upstream and downstream equilibrium states, respectively. After $8{,}000$ burn-in steps, statistics are collected over a further $8{,}000$ steps, with macroscopic fields recorded every $10$ steps.

At each sampling time, the shock center $x_s(t)$ is identified by linear interpolation of the number density between adjacent cell centers using the density-midpoint criterion
\[
    n(x_s(t),t)=\frac{n_1+n_2}{2}.
\]
The instantaneous macroscopic profiles are aligned with their respective shock centers before time averaging. As illustrated in Fig.~\ref{fig:dsmc_schematic}, molecular velocities for MaxEnt fitting are collected from a slab of thickness $\Delta x$ centered at
\begin{equation}
    x_\Gamma(t)=x_s(t)-\lambda_1.
    \label{eq:app_interface_location}
\end{equation}

The local bulk velocity and scalar temperature used in Eq.~\eqref{eq:dsmc_velocity_standardization} are estimated from the interface samples as
\[
    u_\Gamma=2.881697,
    \qquad
    T_\Gamma=2.567156.
\]

Matching the nine moments of the MaxEnt model in Eq.~\eqref{eq:dsmc_maxent_potential} to their empirical estimates yields the fitted parameters
\[
\begin{aligned}
    \theta_1 &=  0.887219, &
    \theta_2 &= -0.450114, &
    \theta_3 &= -0.856505, \\
    \theta_4 &= -0.182376, &
    \theta_5 &= -0.189876, &
    \theta_6 &= -0.009248, \\
    \theta_7 &=  0.008925, &
    \theta_8 &=  0.030955, &
    \theta_9 &= -7.268042.
\end{aligned}
\]

For particle injection into the truncated DSMC domain, the generated velocities are transformed back to $\bm{c}$ using the inverse of Eq.~\eqref{eq:dsmc_velocity_standardization}. The corresponding normalized bulk VDF $f(\bm{c})$ defines the one-sided flux-weighted inflow distribution~\cite{bird1994molecular,sadr2021coupling}:
\begin{equation}
    p_{\mathrm{in}}(\bm{c})
    =
    \frac{
        \max(c_x,0)f(\bm{c})
    }{
        \displaystyle
        \int_{c_x>0}
        c_x f(\bm{c})\,\mathrm{d}\bm{c}
    }.
    \label{eq:app_flux_weighted_inflow}
\end{equation}
A flux-weighted velocity pool is constructed by systematic resampling with weights proportional to $\max(c_{x,i},0)$. The particle flux per unit number density is estimated from $N$ generated velocities as
\[
    \widehat{\Phi}_\Gamma
    =
    \frac{1}{N}
    \sum_{i=1}^{N}\max(c_{x,i},0).
\]

In the shock-aligned coordinate system used to define the truncated domain, the inflow boundary is fixed at $x_\Gamma=-1$. The interface number density $n_\Gamma$ is interpolated from the corresponding reference profile. At each time step, the number of injected particles is sampled from a Poisson distribution with mean $n_\Gamma\widehat{\Phi}_\Gamma\Delta t/W$. Their velocities are drawn uniformly from the flux-weighted pool, and their positions are initialized at $x_\Gamma+c_x\tau$, where $\tau\sim\mathcal{U}(0,\Delta t)$.

The truncated simulation retains the collision model, spatial resolution, time step, particle weight, and downstream Maxwellian reservoir of the full-domain reference simulation. Particles are initialized from local Maxwellian distributions based on the reference macroscopic profiles. After equilibration, the profiles are aligned using the same density-midpoint criterion for comparison.

\section{Additional details for sample-based generation}
\label{app:sample_based}

\subsection{Implementation details}
\label{app:sample_based_implementation}
\label{app:score_networks}
\label{app:collocation}

For sample-based generation in Sec.~\ref{sec:sample_based}, the target score is approximated by a fully connected neural network with $\tanh$ activation functions. The network is trained by minimizing the empirical counterpart of Eq.~\eqref{eq:fisher_variational}, with the divergence computed by automatic differentiation. We use Adam with a constant learning rate of $10^{-4}$, and the training configurations are summarized in Table~\ref{tab:hyperparams_snet}. The trained score networks are kept fixed during subsequent PINN training.

\begin{table}[!htbp]
    \centering
    \caption{Network architectures and training configurations for score estimation. Width and depth denote the number of neurons per hidden layer and the number of hidden layers, respectively.}
    \label{tab:hyperparams_snet}
    \small
    \setlength{\tabcolsep}{6pt}
    \begin{tabular}{ccccc}
        \toprule
        Experiment & Width $\times$ Depth & Target samples & Batch size & Iterations \\
        \midrule
        Sec.~\ref{sec:exp_samp_1d} & $50\times3$ & $10^5$ & $10{,}000$ & $20{,}000$ \\
        Sec.~\ref{sec:exp_samp_high} & $100\times3$ & $10^6$ & $10{,}000$ & $50{,}000$ \\
        \bottomrule
    \end{tabular}
\end{table}

Following the linear interpolation of samples employed in rectified flow~\cite{liu2023flow}, we construct PDE collocation points $(\bm{x}_t,t)$ with
\begin{equation}
    \bm{x}_t=(1-t)\bm{x}_0+t\bm{x}_1,
\end{equation}
where
\begin{equation}
    \bm{x}_0\sim\rho_0,
    \qquad
    \bm{x}_1\sim\hat{\rho}_{\mathrm{data}},
    \qquad
    t\sim\mathcal{U}(0,1),
\end{equation}
and $\hat{\rho}_{\mathrm{data}}$ denotes the empirical distribution of the target samples. Terminal score collocation points are drawn directly from the target samples. The interpolation is used solely to construct collocation points and does not impose straight-line trajectories on the learned probability flow.

\subsection{Multidimensional Gaussian mixtures}
\label{app:multidimensional_gmm}

\subsubsection{Component covariance structures}
\label{app:high_dim_cov}

\textbf{Setting A: Isotropic covariance.}
The component covariance matrices are
\begin{equation}
    \bm{\Sigma}_1=0.8\bm{I}_d,
    \qquad
    \bm{\Sigma}_2=1.2\bm{I}_d.
\end{equation}

\textbf{Setting B: Equicorrelated covariance.}
\begin{equation}
\begin{aligned}
    \bm{\Sigma}_1
    &=0.8\left[(1-0.3)\bm{I}_d+0.3\bm{J}_d\right],\\
    \bm{\Sigma}_2
    &=1.2\left[(1+0.08)\bm{I}_d-0.08\bm{J}_d\right],
\end{aligned}
\end{equation}
where $\bm{J}_d=\bm{1}_d\bm{1}_d^{\mathsf T}$. The pairwise correlation coefficients are $0.3$ and $-0.08$ for the first and second components, respectively.

\textbf{Setting C: Randomly rotated anisotropic covariance.}
\begin{equation}
    \bm{\Sigma}_k=\sigma_k^2\bm{Q}_k^{\mathsf T}\bm{\Gamma}_k\bm{Q}_k,
    \qquad k=1,2,
\end{equation}
where $\sigma_1^2=0.8$ and $\sigma_2^2=1.2$. Each orthogonal matrix $\bm{Q}_k$ is obtained by QR decomposition of a standard Gaussian random matrix, with sign correction to ensure positive diagonal entries in the upper triangular factor. The diagonal matrix $\bm{\Gamma}_k$ contains reciprocal eigenvalue pairs:
\begin{equation}
    \bm{\Gamma}_k=\operatorname{diag}
    \left(
        u_1,\ldots,u_{d/2},
        u_1^{-1},\ldots,u_{d/2}^{-1}
    \right),
    \qquad
    u_j\sim\mathcal{U}(1,2.3).
\end{equation}
The covariance matrices are constructed using independent random seeds for the two components and remain fixed throughout training and evaluation.

For all three settings, the analytical mean and covariance of the target mixture are
\begin{equation}
    \bm{\mu}^*=\bm{0},
    \qquad
    \bm{\Sigma}^*=\frac{1}{2}(\bm{\Sigma}_1+\bm{\Sigma}_2)
    +\bm{\mu}_d\bm{\mu}_d^{\mathsf T},
\end{equation}
which serve as references for evaluating the sample statistics in Sec.~\ref{sec:exp_samp_high}.

\subsubsection{Evaluation of learned densities}
\label{app:gmm_metrics}

The relative $L_2$ density error $E_\rho$ and integrated mass $M_\rho$ are evaluated using importance sampling~\cite{robert1999monte} with the proposal density
\begin{equation}
    r(\bm{x})
    =
    \frac{1}{2}\rho^*(\bm{x})
    +
    \frac{1}{2}\rho_{\mathrm{broad}}(\bm{x}),
\end{equation}
where
\begin{equation}
    \rho_{\mathrm{broad}}(\bm{x})
    =
    \frac{1}{2}\mathcal{N}(\bm{x};-\bm{\mu}_d,2\bm{\Sigma}_1)
    +
    \frac{1}{2}\mathcal{N}(\bm{x};\bm{\mu}_d,2\bm{\Sigma}_2).
\end{equation}
The broader mixture improves coverage of low-probability regions. Using $N=10^6$ independent evaluation points $\bm{z}_i\sim r$, the integrals are approximated by
\begin{equation}
    \int_{\mathbb{R}^d}f(\bm{x})\,\mathrm{d}\bm{x}
    \approx
    \frac{1}{N}\sum_{i=1}^{N}
    \frac{f(\bm{z}_i)}{r(\bm{z}_i)}.
\end{equation}
The analytical target density is used solely for evaluation, and no post-processing normalization is applied to the learned density.

\subsubsection{Discriminator-based estimation of the Jensen--Shannon divergence}
\label{app:js_estimation}

To estimate the JS divergence between the target distribution $P$ and the generated distribution $Q$ from samples, we employ the discriminator-based variational formulation~\cite{nowozin2016f}. A discriminator $D_\omega:\mathbb{R}^d\to(0,1)$ is trained by maximizing
\begin{equation}
    \mathcal{V}(D_\omega)
    =
    \mathbb{E}_{\bm{x}\sim P}
    [\log D_\omega(\bm{x})]
    +
    \mathbb{E}_{\bm{x}\sim Q}
    [\log(1-D_\omega(\bm{x}))].
\end{equation}
The JS divergence is related to the optimal discriminator through
\begin{equation}
    \mathrm{JS}(P\|Q)
    =
    \frac{1}{2}
    \left[
    \sup_D\mathcal{V}(D)+\log 4
    \right].
\end{equation}

The discriminator is a fully connected neural network with three hidden layers of $100$ neurons each and $\tanh$ activation functions. It is trained using Adam for $50{,}000$ iterations with a learning rate of $10^{-5}$ and a batch size of $1{,}000$ samples from each distribution. For each configuration, $10^6$ samples from each distribution are split into $8\times10^5$ training and $2\times10^5$ test samples. The JS estimate is obtained by evaluating the trained discriminator on the held-out test sets. Finite discriminator capacity and optimization errors may lead to underestimation of the divergence, while finite-sample errors may produce small negative estimates.

\section{Implementation details for Bayesian posterior sampling}
\label{app:bayesian}

The Bayesian experiments follow the PINN formulation and training settings in Sec.~\ref{sec:methodology} and Table~\ref{tab:hyperparams_pinns}, respectively. Motivated by the influence of collocation-point selection on PINN accuracy~\cite{WU2023115671}, we extend the trajectory-based PDE collocation approach of~\cite{sun2024dynamical} to terminal score collocation using generated endpoints.

Let $\pi_U$ and $\pi_0$ denote the uniform distribution over $[-2,2]^{32}$ and the standard Gaussian prior $\mathcal{N}(\bm{0},\bm I_{32})$, respectively. The trajectory distribution $\pi_T$ consists of time-matched pairs $(\bm{\xi}_t,t)$ obtained by integrating the probability flow ODE~\eqref{eq:sampling_ode} with the current learned velocity field from $\bm{\xi}_0\sim\pi_0$ to randomly sampled times $t\sim\mathcal{U}(0,1)$. The endpoint distribution $\pi_E$ is obtained by integrating the same ODE from prior samples to $t=1$. For PDE collocation, $\pi_U$ and $\pi_0$ are understood as the corresponding joint spatiotemporal distributions obtained by independently sampling $t\sim\mathcal{U}(0,1)$.

The uniform collocation strategy in Sec.~\ref{sec:bayesian} uses $\pi_U$ for both PDE and terminal score collocation, whereas the mixed strategy uses
\begin{equation}
\begin{aligned}
    \pi_{\mathrm{PDE}}
    &=0.4\pi_U+0.3\pi_0+0.3\pi_T,\\
    \pi_{\mathrm{score}}
    &=0.3\pi_U+0.2\pi_0+0.5\pi_E.
\end{aligned}
\end{equation}
Mixed collocation is activated after $10{,}000$ uniform-collocation warm-up steps. The trajectory and endpoint pools of $4{,}096$ points each are refreshed every $250$ optimization steps using $32$ Euler steps. The generated collocation points are treated as fixed during parameter updates, without propagating gradients through the ODE integration.

For each of the two observation configurations in Sec.~\ref{sec:bayesian}, the HMC reference uses $100$ parallel chains with $1{,}000$ burn-in transitions and $10{,}000$ retained samples per chain, yielding $10^6$ posterior samples. HMC uses a fixed step size of $0.1$, $10$ leapfrog steps per transition, and an identity mass matrix, without adaptation. Unless otherwise specified, predictive statistics are evaluated using $10^6$ generated posterior samples on a spatial grid of $256$ points. The sample-size study uses nested subsets of $10^3$, $10^4$, and $10^5$ samples from a single randomly permuted generated sample pool.

\bibliographystyle{elsarticle-num}
\bibliography{refs}

\end{document}